\documentclass[11pt]{article}
\providecommand{\DeclareRelease}[3]{}
\providecommand{\DeclareCurrentRelease}[2]{}
\usepackage[journal=jcap,stage=submission,logging=stdout]{jsty3-author}

\usepackage{xcolor}

\newcommand{\dd}{\mathrm{d}}          
\newcommand{\ee}{\mathrm{e}}          
\newcommand{\Mp}{M_{\rm Pl}}          
\newcommand{\Rcal}{\mathcal{R}}       
\newcommand{\Pcal}{\mathcal{P}}       
\newcommand{\safeincludegraphics}[2][]{%
  \IfFileExists{#2}%
    {\includegraphics[#1]{#2}}%
    {\fbox{\parbox{0.6\textwidth}{\centering\vspace{2em}%
      Missing figure: \texttt{\detokenize{#2}}\vspace{2em}}}}}

\title{Primordial Black Holes from Hyperinflation to Slow-Roll Inflation and Back}
\author{a}{Amjad Ashoorioon}{amjad@ipm.ir}{0000-0003-4795-6694}
\author{a}{Navid Talebizadeh}{navidtalebizadeh@ipm.ir}{0009-0000-5203-7962}
\affiliation{a}{School of Physics, Institute for Research in Fundamental Sciences, Tehran, Iran}

\abstract{
On a negatively curved field space, the inflationary trajectory can remain close to the
radial slow-roll solution long after that solution has lost stability. We show that the
residual angular velocity controls both the delay before hyperinflation resumes and the
amplitude of the curvature perturbations generated in the transition. A $\delta N$
argument based on the conservation of angular momentum gives the curvature power
spectrum in terms of the angular velocity at horizon exit, in agreement with the full
coupled perturbation equations. We construct a potential with two \emph{moderate} changes in
its logarithmic slope, which produces two stages of hyperinflation separated by an
intermediate slow-roll phase. For the same potential shape, inflationary duration and
scalar amplitude at the CMB pivot, the peak curvature power is about
$1.5\times10^7$ times larger in the hyperbolic model than in flat field space. For a pivot scale that exits the Hubble radius 60 e-folds
before the end of inflation, we obtain $n_s\simeq0.970$ and $r\simeq1.7\times10^{-3}$,
while the curvature power spectrum develops a peak
$\mathcal{P}_{\mathcal{R}}\simeq3.7\times10^{-2}$ at
$k\simeq5.5\times10^{13}\,\mathrm{Mpc}^{-1}$. Assuming radiation domination at horizon re-entry, this yields an extended primordial black
hole mass distribution peaked at $M\simeq2.6\times10^{18}\,\mathrm{g}$. In the
Press--Schechter estimate adopted here, primordial black holes can account for all of the
dark matter for some values of the collapse threshold. We discuss the sensitivity of the abundance to the collapse threshold and
to the counting conventions, and compare the mass distribution with selected
observational constraints.}

\AtBeginDocument{\nolinenumbers}
\begin{document}

\section{Introduction}\label{sec:intro}

Cosmological inflation was proposed to explain why regions that appear causally disconnected
in the standard hot Big Bang evolution share nearly identical properties, and why the spatial
curvature of the observable Universe is so small~\cite{Starobinsky_1980,Guth_1981,Linde_1982,Albrecht_1982}.
The accelerated expansion that solves these problems also stretches quantum fluctuations to
cosmological scales, so that the primordial inhomogeneities that seeded structure formation
carry information about the dynamics of the very early Universe~\cite{Mukhanov_1992}.
Measurements of the cosmic microwave background (CMB) favor predominantly adiabatic
perturbations with a nearly scale-invariant, slightly red scalar spectrum, and place stringent
upper bounds on primordial gravitational waves~\cite{Planck2018X,BK18,Tristram2022r}. These
observations constrain inflation only while the observed modes leave the Hubble radius; they
leave considerable freedom for the dynamics to change during the remaining e-folds.

A single scalar field slowly rolling down its potential provides a simple description of the
observed spectrum. Whether this description is adequate becomes a pressing question when
inflation is embedded in a theory with several scalar degrees of freedom. Compactifications
of higher-dimensional theories, for example, give rise to moduli describing the size and shape
of the compact space, as well as axions descending from higher-dimensional gauge
potentials~\cite{Baumann:2014nda}. A consistent reduction to a single dynamical field requires
control over the masses of the remaining fluctuations and over the time dependence of their
couplings to the inflationary trajectory. Even a field heavier than the Hubble scale can affect
the propagation of the light mode if the trajectory bends sufficiently
rapidly~\cite{Achucarro:2010da,Cespedes:2012hu,Ashoorioon:2008qr,Ashoorioon:2025iid}.

In multifield inflation it is useful to decompose the fluctuations into a component tangent to
the background trajectory and components orthogonal to it. The former is a local displacement
along the inflationary history, whereas the latter, the entropic perturbations, move
neighboring regions onto different trajectories. When the trajectory turns, entropic
perturbations source the curvature perturbation on super-Hubble
scales~\cite{GordonWandsBassettMaartens2001,GrootNibbelinkVanTent2002,Gong:2016qmq}.
A purely adiabatic spectrum at the end of inflation can therefore retain information about
fields that no longer contribute appreciably to the background energy density, and the final
spectrum depends on the evolution between Hubble exit and the approach to the adiabatic regime.

The geometry of the scalar manifold plays a direct role in this evolution. In a nonlinear sigma
model the kinetic terms define a field-space metric, which determines both the covariant
acceleration of the background and the relative acceleration of neighboring trajectories.
Curved field spaces arise naturally in supergravity and string
compactifications~\cite{Ferrara:1989bc,Baumann:2014nda}. A familiar example is a complex
modulus $T$ with K\"ahler potential proportional to $-\ln(T+\bar T)$, whose kinetic term,
proportional to $\partial_\mu T\,\partial^\mu\bar T/(T+\bar T)^2$, is the metric of the
hyperbolic half-plane. The equivalent disk geometry underlies the superconformal
$\alpha$-attractors~\cite{Kallosh:2013yoa,Carrasco:2015rva}, in which the large proper distance
to the boundary stretches a potential that is regular in the disk coordinate into a plateau in
the canonical radial field. The same geometry has a second consequence when the angular degree
of freedom takes part in the motion.

To see this, consider the hyperbolic plane of curvature $-1/L^2$, with line element
$\dd\phi^2+f^2(\phi)\dd\theta^2$ and $f(\phi)=L\sinh(\phi/L)$. For $\phi\gg L$ the circumference
of a circle of constant $\phi$ grows exponentially with its geodesic distance from the origin.
For a radial potential, $V=V(\phi)$, the comoving angular momentum $J=a^3f^2\dot\theta$ is
conserved, so the physical angular speed is $f|\dot\theta|=|J|/(a^3f)$. During inward motion
the shrinking of $f$ can compensate for the dilution by the expansion: an inward displacement
of about $3L$ per e-fold keeps the angular speed almost constant while the scale factor grows
exponentially.

Brown identified the inflationary solution supported by this mechanism and called it
hyperinflation (HI)~\cite{Brown:2017osf}. On this turning solution the angular motion adds a
centrifugal force to the radial equation, which balances part of the potential gradient and
keeps the radial drift small even on a potential too steep for conventional slow roll (SR).
The curvature radius sets the radial displacement per e-fold, while the slope sets the angular
speed required to sustain the turn. Brown also found a transient amplification of fluctuations
in the coupled radial and angular system, which makes the perturbations central to the
phenomenology of HI.

Mizuno and Mukohyama~\cite{MizunoMukohyama2017} developed the perturbation theory of HI beyond
the nearly de Sitter approximation. They introduced parameters describing the slow variation of
the background, computed the curvature power spectrum, and related its tilt and running to the
evolution of the inflationary solution. Their analysis distinguished power-law from
exponential-type potentials; this distinction is relevant below, where the quadratic potential
provides a simple example of sustained HI that, however, gives a blue spectrum on CMB scales.
Since the amplitude depends exponentially on the turning parameter $h\simeq\Omega/H$,
$\mathcal P_{\mathcal R}\propto\ee^{2qh}$ with $q\simeq0.92$, the tilt acquires a term
$qh\eta\simeq2q\,dh/dN$, $n_s-1\simeq-2\epsilon+qh\eta$~\cite{MizunoMukohyama2017}. For
$h\gg1$ even a slow drift of the turn rate can therefore dominate the scale dependence of
the spectrum, unless the potential is close to exponential, for which $\eta=0$.

Bjorkmo and Marsh~\cite{BjorkmoMarsh2019} established the attractor properties of HI and
generalised it to an arbitrary number of fields and to potentials without rotational symmetry.
They also showed how HI can follow a stage of radial SR, and examined the restrictions imposed by
the duration of inflation and by the observed scalar spectrum on models with steep potentials and
limited field excursions. Bjorkmo~\cite{Bjorkmo:2019fls} subsequently characterised rapid-turn
attractors more generally, as solutions in which the direction of the field velocity changes
rapidly while its magnitude varies slowly. These developments place HI in a wider class of
non-geodesic inflationary solutions that includes other mechanisms for sustaining a turn, such
as angular inflation and sidetracked inflation~\cite{Christodoulidis:2018qdw,Garcia-Saenz:2018ifx}.

A complementary way of understanding the onset of turning is to examine the stability of the
radial trajectory. Negative field-space curvature lowers the effective mass squared of entropic
fluctuations and can destabilise an initially stable inflationary
solution~\cite{Renaux-Petel:2015mga}. Christodoulidis, Roest and
Sfakianakis~\cite{Scaling,Bifurcations} analysed inflationary attractors as scaling solutions and
showed how bifurcations organize transitions between geodesic and non-geodesic motion. For a
radial potential on the hyperbolic plane, the symmetry under reversal of the angular velocity
gives two equivalent turning solutions. As we show in Sec.~\ref{sec:exchange}, in the
large-radius regime these branches meet the radial solution when the logarithmic slope
$s=V_{,\phi}/V$ reaches a critical value $s_c\simeq3L$ (in reduced Planck units), where the
angular growth rate changes sign.

The loss of stability and the onset of appreciable turning are, however, physically distinct
events. A long period of radial SR can suppress the angular velocity by many orders of magnitude
before the critical slope is reached, and the subsequent growth must undo this suppression before
the angular motion can influence the radial acceleration. For exactly vanishing angular momentum
the trajectory remains radial by symmetry, even on the unstable branch; for a small nonzero
angular momentum the time of departure depends on the preceding evolution. If the potential
steepens during this delay, the trajectory leaves SR at a slope considerably larger than the
critical one. The delay therefore affects both the position and the strength of the resulting
feature in the background.

The perturbations raise a related question. A rapid turn can amplify a band of modes as they
approach Hubble exit, and interactions during this interval can leave characteristic signatures
in higher-order correlation functions. Fumagalli et al.~\cite{Fumagalli:2019noh} found an
enhanced bispectrum in flattened momentum configurations, and Bjorkmo, Ferreira and
Marsh~\cite{Bjorkmo:2019qno} analysed the growth of the linear modes and the cancellations that
control higher-order correlators, showing how perturbative control can be maintained in
rapid-turn models despite a substantial linear amplification. The size of nonlinear effects must
nevertheless be assessed for the particular background and amplitude of
interest~\cite{Iacconi:2023slv}. In a model with successive inflationary phases, fluctuations
generated during a nearly radial stage can also shift the time at which the turn begins. This
second effect can be studied by comparing the integrated expansion of neighboring
regions~\cite{SasakiStewart1996,LythMalikSasaki2005}.

One motivation for studying such transitions is the possibility of enhancing the curvature
spectrum on scales much smaller than those probed by the CMB. In single-field models a
sufficiently flat region near an inflection point leads to a transient violation of slow roll,
during which the curvature perturbation grows outside the Hubble
radius~\cite{GarciaBellidoRuizMorales2017,GermaniProkopec2017,MotohashiHu2017,BallesterosTaoso2018} \footnote{A sudden sign change in the quartic term of the sixth-order polynomial dispersion relation for curvature perturbations, as motivated by the Extended EFT of Inflation \cite{Ashoorioon:2018uey,Ashoorioon:2018ocr}, can also lead to similar enhancements in the primordial power spectrum \cite{Ashoorioon:2019xqc}.}
In multifield models a localized turn can instead concentrate the transfer from entropic to
curvature fluctuations in a finite range of
wavenumbers~\cite{PalmaSypsasZenteno2020,FumagalliRenauxPetelRonayneWitkowski2020,BragliaEtAl2020}.
Of particular relevance here, Iacconi et al.~\cite{Iacconi:2021ltm} studied small-scale
amplification in single-field and multifield $\alpha$-attractors and showed how geometrical
destabilisation and non-geodesic motion affect the shape of the enhanced spectrum. The scale
dependence of the enhancement can thus help to identify the process responsible for it.

A sufficiently large enhancement can lead to the formation of primordial black holes (PBHs).
The idea that overdense regions in the early Universe collapse into black holes, with masses set
by the horizon mass at formation, was developed in Refs.~\cite{Hawking1971,CarrHawking1974,Carr_1975}.
During radiation domination, pressure opposes collapse on sub-Hubble scales, but a sufficiently
large overdensity can overcome it as it re-enters the horizon. Since the horizon mass at re-entry
scales approximately as $k^{-2}$, the position of a peak in the primordial spectrum selects a
characteristic PBH mass, while its width and shape determine how the formation probability varies
over neighboring masses~\cite{SasakiSuyamaTanakaYokoyama2018,OzsoyTasinato2023Review}.

PBHs are of interest as a dark matter candidate because their energy density redshifts more
slowly than radiation, so that a small energy fraction at formation can correspond to an
appreciable dark matter fraction today~\cite{CarrKuhnel2020,GreenKavanagh2021}. For
approximately Gaussian perturbations, formation probes the far tail of the distribution and
typically requires a curvature power of order $10^{-2}$ on the relevant scales. The required
amplitude depends on the shape of the spectrum, the smoothing prescription and the collapse
threshold~\cite{YoungByrnesSasaki2014,AndoInomataKawasaki2018,Musco2019,EscrivaGermaniSheth2020,Gow2021},
and even for Gaussian curvature perturbations the nonlinear relation between curvature and density
can substantially modify the inferred abundance~\cite{Young:2019yug}. This sensitivity to the tail
makes PBH formation a demanding application of linear inflationary perturbation theory.

The observational consequences also depend on how the PBH mass density is distributed.
Evaporation searches are most sensitive to the low-mass tail, while gravitational microlensing
probes larger masses~\cite{Carr2021Constraints,GreenKavanagh2021}. Limits are usually quoted for
a monochromatic population; applying them to an extended population requires summing the
contributions of the full mass distribution to each observable over the range in which its
response is known~\cite{Carr2017Extended}. This is particularly important when the peak of the
distribution lies between the mass ranges probed by different observations.

In this work we investigate how the angular motion that survives an intermediate stage of SR
connects the background transition to the small-scale curvature spectrum. We first establish the
planar reduction of the homogeneous dynamics for a radial potential on $\mathsf H^d$. We then
derive a departure condition by following the angular velocity from its initial value until its
contribution to the radial acceleration becomes appreciable, and, by varying the initial angular
velocity at fixed potential, isolate the effect of the delay on the transition. Next, we use the
conservation of angular momentum in the $\delta N$ formalism to relate a fluctuation of the
angular velocity to a change in the local duration of inflation. Once neighboring trajectories
have converged to the same final HI solution, the angular contribution to the curvature
perturbation is approximately one third of the fractional perturbation of the angular velocity on
an initial spatially flat slice. This explains how a background component that has become
dynamically negligible can have a large effect on the final spectrum.

We use this result to construct a radial potential whose logarithmic slope crosses the critical
value twice. CMB modes leave the Hubble radius during the first stage of HI; the intervening stage
of nearly radial motion suppresses the angular velocity and enhances the sensitivity of the local
expansion to angular fluctuations; and the return to HI limits the range of scales over which this
enhancement operates. We compare our analytical estimates with a numerical solution of the coupled
perturbation equations and examine the validity of the linear treatment near the peak. To assess the role of field-space curvature, we repeat
the calculation in flat field space, keeping the potential shape fixed
and matching the duration of inflation and the scalar amplitude at the CMB pivot. Finally,
assuming radiation domination at re-entry, we estimate the resulting PBH mass distribution,
quantify its sensitivity to the collapse threshold, and compare it with selected observational
bounds.

The paper is organized as follows. In Sec.~\ref{sec:background} we derive the background
equations, establish planarity and identify the inflationary attractors. Section~\ref{sec:transition}
analyzes the delay in leaving SR and its effect on the subsequent evolution. In
Sec.~\ref{sec:perturbations} we study linear perturbations, develop the $\delta N$ estimate and
apply it to the model with two transitions. Section~\ref{sec:pbh} relates the enhanced curvature
spectrum to PBH formation, the present abundance and observational constraints. We summarize our
results and discuss open questions in Sec.~\ref{sec:conclusions}. Appendix~\ref{app:dynamics}
derives the local stability conditions of the two inflationary branches.

\section{Background dynamics of hyperinflation}\label{sec:background}
\subsection{Hyperbolic space $\mathsf H^d$: background equations and planarity}\label{sec:planarity}

We write the metric of the $d$-dimensional hyperbolic space $\mathsf H^d$ in geodesic polar coordinates,
\begin{equation}
ds^2=d\phi^2+f(\phi)^2\,d\Omega_{d-1}^2,\qquad f(\phi)=L\sinh(\phi/L),
\label{eq:Hd_metric}
\end{equation}
where $\phi$ is the radial coordinate and $d\Omega_{d-1}^2$ is the line element of the unit sphere $S^{d-1}$. A point of $S^{d-1}$ is conveniently described by a unit vector $\mathbf e\in\mathbb R^d$, $\mathbf e\cdot\mathbf e=1$, so that $d\Omega_{d-1}^2=d\mathbf e\cdot d\mathbf e$. For homogeneous fields in a spatially flat FLRW background, the Lagrangian is
\begin{equation}
\mathcal L=a^3\Big[\tfrac12\dot\phi^2+\tfrac12 f^2\,\dot{\mathbf e}\cdot\dot{\mathbf e}-V(\phi)+\tfrac12\mu\,(\mathbf e\cdot\mathbf e-1)\Big],
\label{eq:Lag_Hd}
\end{equation}
where the Lagrange multiplier $\mu$ imposes the constraint. Varying with respect to $\mathbf e$ gives $\frac{d}{dt}\big(a^3f^2\dot{\mathbf e}\big)=a^3\mu\,\mathbf e$. Projecting onto $\mathbf e$ and using $\mathbf e\cdot\dot{\mathbf e}=0$, and hence $\mathbf e\cdot\ddot{\mathbf e}=-\dot{\mathbf e}\cdot\dot{\mathbf e}$, fixes $\mu=-f^2\,\dot{\mathbf e}\cdot\dot{\mathbf e}$. The equations of motion of the angular and radial fields are then
\begin{align}
&\ddot{\mathbf e}+\Big(3H+2\frac{f_{,\phi}}{f}\dot\phi\Big)\dot{\mathbf e}+(\dot{\mathbf e}\cdot\dot{\mathbf e})\,\mathbf e=0,
\label{eq:eom_e}\\
&\ddot\phi+3H\dot\phi-f f_{,\phi}\,\dot{\mathbf e}\cdot\dot{\mathbf e}+V_{,\phi}=0.
\label{eq:eom_phi}
\end{align}

\paragraph*{Conserved angular momentum.}
If the potential depends only on the radial field, $V=V(\phi)$, the Lagrangian~\eqref{eq:Lag_Hd} is invariant under rotations $\mathbf e\to R\,\mathbf e$, $R\in O(d)$. The associated Noether charges form the antisymmetric tensor
\begin{equation}
J^{AB}\equiv a^3f^2\big(e^A\dot e^B-e^B\dot e^A\big)=a^3f^2\,(\mathbf e\wedge\dot{\mathbf e})^{AB},\qquad A,B=1,\dots,d .
\label{eq:J}
\end{equation}
Using $\dot{\mathbf e}\wedge\dot{\mathbf e}=0$, the time derivative of Eq.~\eqref{eq:J} is
\begin{equation}
\dot J^{AB}=\frac{d(a^3f^2)}{dt}\,(\mathbf e\wedge\dot{\mathbf e})^{AB}+a^3f^2\,(\mathbf e\wedge\ddot{\mathbf e})^{AB}.
\end{equation}
Eliminating $\ddot{\mathbf e}$ with Eq.~\eqref{eq:eom_e} and noting that the coefficient of the friction term there is exactly the logarithmic derivative of $a^3f^2$, $\frac{d}{dt}\ln(a^3f^2)=3H+2f_{,\phi}\dot\phi/f$, the first term cancels and we are left with
\begin{equation}
\dot J^{AB}=-a^3f^2\,(\dot{\mathbf e}\cdot\dot{\mathbf e})\,(\mathbf e\wedge\mathbf e)^{AB}=0 .
\label{eq:Jdot}
\end{equation}

\paragraph*{Planarity.}
At the initial time $t_0$, define the orthonormal pair
$\hat u\equiv\mathbf e(t_0)$ and $\hat v\equiv\dot{\mathbf e}(t_0)/\omega_0$, with $\omega_0\equiv|\dot{\mathbf e}(t_0)|$; they are orthogonal because $\mathbf e\cdot\dot{\mathbf e}=0$. We assume $\omega_0\neq0$.\footnote{If $\omega_0=0$, then $J^{AB}=0$, $\mathbf e$ remains constant and the motion is purely radial, hence trivially planar.}
Then $J(t_0)=a_0^3f_0^2\,\omega_0\,\hat u\wedge\hat v$, and the conservation of $J$ implies, at all times,
\begin{equation}
\mathbf e\wedge\dot{\mathbf e}=c(t)\,\hat u\wedge\hat v,\qquad
c(t)=\frac{a_0^3f_0^2\,\omega_0}{a(t)^3f(t)^2}>0 .
\label{eq:wedge}
\end{equation}
Let $\hat n$ be any unit vector orthogonal to both $\hat u$ and $\hat v$. Contracting Eq.~\eqref{eq:wedge} with $\hat n$ gives
\begin{equation}
(\mathbf e\cdot\hat n)\,\dot{\mathbf e}-(\dot{\mathbf e}\cdot\hat n)\,\mathbf e=0 .
\label{eq:contract}
\end{equation}
Because $c(t)\neq0$, Eq.~\eqref{eq:wedge} requires $\dot{\mathbf e}\neq0$, and since $\dot{\mathbf e}\perp\mathbf e$ the two vectors are linearly independent. Both coefficients in Eq.~\eqref{eq:contract} must therefore vanish, $\mathbf e\cdot\hat n=\dot{\mathbf e}\cdot\hat n=0$, for every such $\hat n$. The trajectory thus remains in the plane $\mathrm{span}\{\hat u,\hat v\}$, i.e.\ on a great circle of $S^{d-1}$, and can be parametrised as
\begin{equation}
\mathbf e=\cos\theta\,\hat u+\sin\theta\,\hat v,\qquad \dot{\mathbf e}\cdot\dot{\mathbf e}=\dot\theta^2 .
\end{equation}
Substituting into Eq.~\eqref{eq:eom_e}, the components along $\mathbf e$ (the centripetal terms) cancel identically. The component along $\partial_\theta\mathbf e$ gives
\begin{equation}
\ddot\theta+\Big(3H+2\frac{f_{,\phi}}{f}\dot\phi\Big)\dot\theta=0
\quad\Longleftrightarrow\quad
\frac{d}{dt}\big(a^3f^2\dot\theta\big)=0,
\end{equation}
and Eq.~\eqref{eq:eom_phi} becomes $\ddot\phi+3H\dot\phi-ff_{,\phi}\dot\theta^2+V_{,\phi}=0$. These are exactly the equations of the two-field model with field-space metric $d\phi^2+f^2d\theta^2$ (Sec.~\ref{sec:twofield}). The magnitude of $J$, $a^3f^2\dot\theta=a_0^3f_0^2\,\omega_0$, is the conserved angular momentum of that model.

We conclude that \emph{for a radial potential, the background evolution of hyperinflation in $\mathsf H^d$ is, for any $d\ge2$, exactly that of the two-field model}: the remaining $d-2$ angular directions are never excited. The proof uses only the $O(d)$ symmetry, so it holds for any warp factor $f(\phi)$. The statement concerns the background only: the perturbations transverse to the orbital plane are still present at the quantum level and lie outside the two-field perturbation calculation (see Sec.~\ref{sec:conclusions}).

\subsection{Two-field hyperinflation}\label{sec:twofield}

Hyperinflation~\cite{Brown:2017osf} is an inflationary mechanism that relies on the
\emph{negative curvature of field space} rather than on a flat potential. In a
negatively curved field space the inflaton can orbit fast around the origin, and the
resulting centrifugal force balances the gradient of the potential. Inflation is
therefore possible even when the potential is too steep for slow roll. By
Sec.~\ref{sec:planarity}, for a radial potential it is sufficient to consider two
fields, $\phi$ and $\theta$, with the hyperbolic field-space metric
\begin{equation}
  ds^2=d\phi^2+f(\phi)^2\,d\theta^2,\qquad f(\phi)=L\sinh(\phi/L),
  \label{eq:rev_metric}
\end{equation}
where $L$ is the curvature radius of field space; the Gaussian curvature is
$K=-f_{,\phi\phi}/f=-1/L^2$. The potential $V(\phi)$ depends only on the radial
field. The background equations of motion are
\begin{align}
  \ddot\phi+3H\dot\phi-f f_{,\phi}\,\dot\theta^2+V_{,\phi}&=0,
  \label{eq:rev_phi}\\
  \frac{d}{dt}\big(a^3f^2\dot\theta\big)&=0,
  \label{eq:rev_theta}
\end{align}
and the Friedmann equation reads
\begin{equation}
  3M_{\rm Pl}^2 H^2=\tfrac12\dot\phi^2+\tfrac12 f^2\dot\theta^2+V .
  \label{eq:rev_fried}
\end{equation}
The term $-ff_{,\phi}\dot\theta^2$ in Eq.~\eqref{eq:rev_phi} is the centrifugal
force. Eq.~\eqref{eq:rev_theta} expresses the conservation of the comoving angular
momentum $a^3f^2\dot\theta$, which follows from the shift symmetry
$\theta\to\theta+{\rm const}$ (the two-field form of the conserved tensor $J^{AB}$ of
Sec.~\ref{sec:planarity}).

\begin{figure}[t]
\centering
\includegraphics[width=\textwidth]{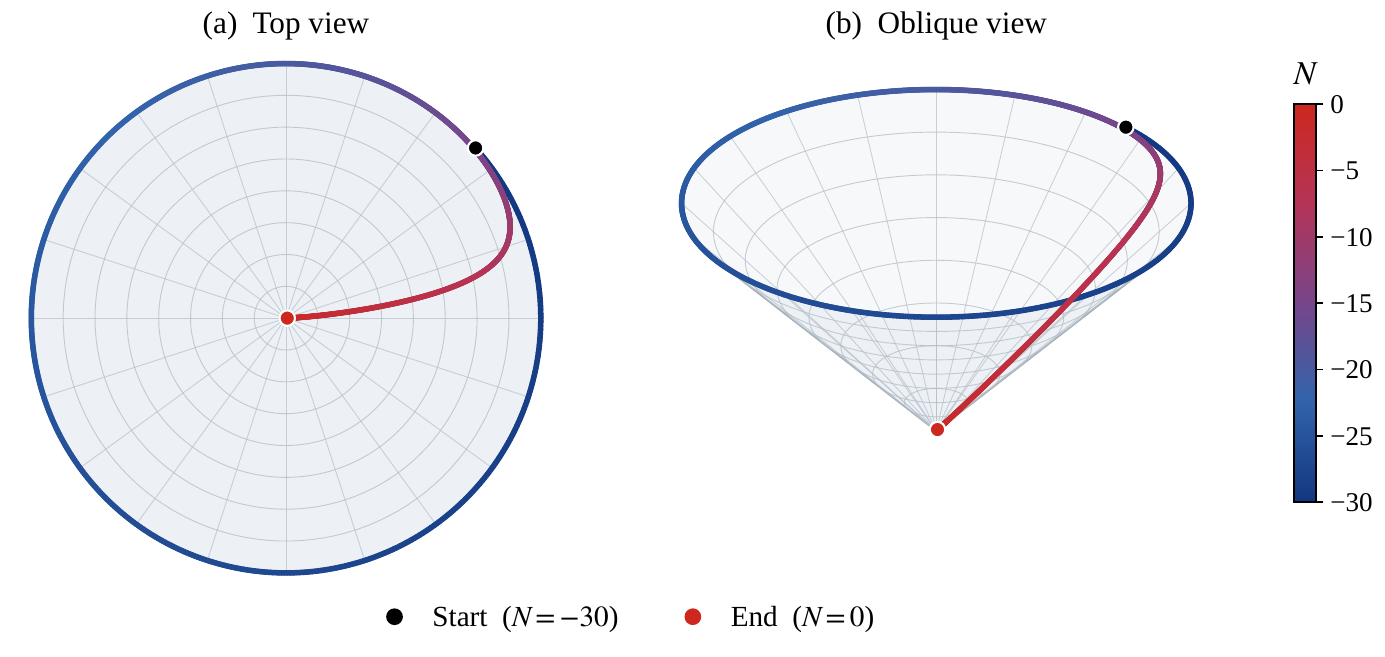}
\caption{Background trajectory of the $m^2\phi^2$ model on the hyperbolic field space
$ds^2=d\phi^2+L^2\sinh^2(\phi/L)\,d\theta^2$, drawn on the hyperboloid model of the
hyperbolic plane, i.e.\ at the embedding coordinates
$(L\sinh(\phi/L)\cos\theta,\,L\sinh(\phi/L)\sin\theta,\,L\cosh(\phi/L))$, and seen from
two viewpoints (left: along the symmetry axis; right: from the side). The trajectory is only shown for the last 30 e-folds. The curve is
coloured by the number of e-folds $N$ (colour bar) and is shown from $N=-30$ (black dot)
to the end of inflation at $N=0$ (red dot). Parameters: $V=\tfrac12 m^2\phi^2$ with
$m=1.27\times10^{-6}M_{\rm Pl}$ and $L=0.05\,M_{\rm Pl}$. Initial conditions:
$\phi_i=210\,L=10.5\,M_{\rm Pl}$, $\theta_i=\pi/2$, $\phi'_i=-3L$, with $\theta'_i$ at the
hyperinflation fixed point. The trajectory starts on the hyperinflation attractor and
spirals around the symmetry axis while $\phi$ decreases.}
\label{fig:traj3d}
\end{figure}

\subsection{The two attractors: hyperinflation and slow roll}\label{sec:attractors}

By Eq.~\eqref{eq:rev_theta} the comoving angular momentum $a^3f^2\dot\theta$ is
conserved, so the transverse (orthonormal) velocity scales as
$f\dot\theta\propto 1/(a^3f)$. It therefore stays constant if the lever arm shrinks as
$f\propto a^{-3}$. Taking the logarithm and differentiating with respect to
$N=\ln a$ gives $(f_{,\phi}/f)\,d\phi/dN=-3$, i.e.\
$d\phi/dN=-3L\tanh(\phi/L)$. For $\phi\gg L$, where $f\simeq\frac L2 e^{\phi/L}$, this is
\begin{equation}
  \frac{d\phi}{dN}\simeq-3L,\qquad\text{equivalently}\qquad
  \dot\phi\simeq-3HL .
  \label{eq:rev_attractor}
\end{equation}
This is the hyperinflation (HI) attractor: the angular momentum is not diluted by the
expansion, because the radial motion shrinks the lever arm $f$ exactly as fast as
$a^{-3}$ requires.

Neglecting $\ddot\phi$ in Eq.~\eqref{eq:rev_phi}, using
Eq.~\eqref{eq:rev_attractor} and $f_{,\phi}/f\simeq1/L$, the centrifugal force must
balance the potential gradient against the Hubble friction, which fixes the transverse
speed,
\begin{equation}
  (f\dot\theta)^2\simeq L\,V_{,\phi}-9H^2L^2 .
  \label{eq:rev_vperp}
\end{equation}
Inserting $\dot\phi^2=9H^2L^2$ and Eq.~\eqref{eq:rev_vperp} into
Eq.~\eqref{eq:rev_fried}, the $9H^2L^2$ terms cancel, and with
$\epsilon=(\dot\phi^2+f^2\dot\theta^2)/(2H^2)=LV_{,\phi}/(2H^2)$ we obtain
\begin{equation}
  H^2\simeq\frac{1}{3 M_{\rm Pl}^2}\Big(V+\frac{L}{2}V_{,\phi}\Big),\qquad
  \epsilon\simeq\frac{3y}{1+y},\qquad y\equiv\frac{L V_{,\phi}}{2V}.
  \label{eq:rev_H}
\end{equation}
Note that Eq.~\eqref{eq:rev_attractor} holds only at leading order in
$\epsilon$; keeping $w=f\dot\theta/H$ rather than $f\dot\theta$ constant gives the
exact fixed point $d\phi/dN=-(3-\epsilon)L$.

Three features follow.
(i)~The radial speed is fixed by the geometry, not by the potential, so the number of
e-folds is $N\simeq\Delta\phi/(3L)$.
(ii)~Inflation ($\epsilon<1$) is possible even for a steep potential, provided $L$
is small: the kinetic energy is stored mainly in the (nearly constant) angular motion,
and $\epsilon\simeq3y$ for $y\ll1$.
(iii)~The attractor exists only where the right-hand side of
Eq.~\eqref{eq:rev_vperp} is positive. With Eq.~\eqref{eq:rev_H} this is, at leading
order in $L$,
\begin{equation}
  s(\phi)\equiv\frac{V_{,\phi}}{V}>3L ,
  \label{eq:rev_exist}
\end{equation}
so for a given potential the attractor exists only in the range of $\phi$ where the
logarithmic slope exceeds $3L$; elsewhere the evolution is ordinary slow roll or
kinetic domination. The exact threshold, including the $\mathcal O(\epsilon)$
corrections dropped here, is the critical slope $s_c$ of Eq.~\eqref{eq:sc}.
Inflation ends when $\epsilon=1$, i.e.\ $y=1/2$, or $L V_{,\phi}/V\simeq1$.

\subsubsection{Reduced equations in e-folds}\label{sec:efold}

Since the motion is planar for $V=V(\phi)$ (Sec.~\ref{sec:planarity}), we work with the
two-field system. We use the number of e-folds $N=\ln a$ as time variable
($'\equiv d/dN$, $M_{\rm Pl}=1$) and the orthonormal angular velocity
\begin{equation}
 w\equiv f\,\theta'=\frac{f\dot\theta}{H},\qquad
 \epsilon=\tfrac12\big(\phi'^2+w^2\big),\qquad H^2=\frac{V}{3-\epsilon},
 \label{eq:w_def}
\end{equation}
where the last relation is the Friedmann equation~\eqref{eq:rev_fried}. In these
variables the field equations~\eqref{eq:rev_phi}--\eqref{eq:rev_theta} become
\begin{align}
 \phi''&=-(3-\epsilon)\big[\phi'+s(\phi)\big]+\frac{f_{,\phi}}{f}\,w^2, \label{eq:phipp}\\
 w'&=-\Big[(3-\epsilon)+\frac{f_{,\phi}}{f}\,\phi'\Big]\,w, \label{eq:wp}
\end{align}
with $s=V_{,\phi}/V$ the logarithmic slope of Eq.~\eqref{eq:rev_exist}. In
Eq.~\eqref{eq:phipp} the first term contains the Hubble friction and the slope force
$V_{,\phi}/H^2=(3-\epsilon)\,s$, and the last term is the centrifugal force. Because $H$
has been eliminated, Eqs.~\eqref{eq:phipp}--\eqref{eq:wp} together with
$\phi'=d\phi/dN$ form a closed autonomous system for $(\phi,\phi',w)$, in which the
potential enters only through $s(\phi)$: the e-fold dynamics is independent of the
normalisation of $V$.

Eq.~\eqref{eq:rev_theta} provides an exact first integral. The variable
$u\equiv f^2\theta'=f\,w$ is the conserved angular momentum divided by $a^3H$,
$u=a^3f^2\dot\theta/(a^3H)$, and therefore obeys
\begin{equation}
 u'=-(3-\epsilon)\,u\qquad\Longrightarrow\qquad
 u=u_i\,\frac{H_i}{H}\,e^{-3(N-N_i)} ,
 \label{eq:u}
\end{equation}
where we used $H'/H=-\epsilon$. Hence
\begin{equation}
 w=\frac{u}{f}\propto\frac{e^{-3N}}{f(\phi)\,H}.
 \label{eq:wsol}
\end{equation}
The angular velocity is diluted as $e^{-3N}$ by the expansion, but is
\emph{enhanced} as $\phi$ decreases and the lever arm $f\simeq\frac L2e^{\phi/L}$
shrinks. The outcome of this competition depends on the radial speed: for slowly
varying $H$, $d\ln w/dN\simeq-3-\phi'/L$. On the HI attractor, $\phi'\simeq-3L$, the
two effects cancel and $w$ is constant. On a slow-roll trajectory, $\phi'\simeq-s$, so
$w\propto e^{-(3-s/L)N}$: $w$ decays for $s<3L$ and grows for $s>3L$. This competition
is what drives the transitions between the slow-roll and hyperinflation attractors
discussed below.

\subsubsection{The slow-roll attractor and the exchange of stability}\label{sec:exchange}

For $\phi\gg L$ one has $f_{,\phi}/f\to1/L$ and $f\propto e^{\phi/L}$. The slope $s(\phi)$
varies on a scale $\Delta\phi=\mathcal O(1)$, slowly compared with the relaxation of
$(\phi',w)$, which takes $\mathcal O(1)$ e-folds \footnote{The slope $s(\phi)$ varies over $\Delta\phi=\mathcal O(1)$. Since the field moves by only
$|\phi'|\simeq3L$ (HI) or $s$ (SR) per e-fold, $s$ changes over several e-folds, whereas
small deviations of $(\phi',w)$ from a fixed point decay at the rates of
Eqs.~\eqref{eq:wSR} and \eqref{eq:HIlocal}, $|{\rm Re}\,\lambda|=\mathcal O(1)$, i.e.\
within about one e-fold. We may therefore treat $s$ as a parameter and look for the fixed
points of Eqs.~\eqref{eq:phipp}--\eqref{eq:wp} in $(\phi',w)$; the approximation fails
near $s=s_c$, where the angular rate on the SR branch vanishes (Sec.~\ref{sec:transition}).}.We may therefore treat $s$ as a
parameter and look for the fixed points of Eqs.~\eqref{eq:phipp}--\eqref{eq:wp} in the
variables $(\phi',w)$. With $y\equiv Ls/2$ there are two:
\begin{center}
\begin{tabular}{lccc}
\hline\hline
 & $\phi'$ & $w^2$ & $\epsilon$\\ \hline
SR & $-s$ & $0$ & $s^2/2$\\[2pt]
HI & $-(3-\epsilon)L$ &
 $L(3-\epsilon)\big[s-(3-\epsilon)L\big]$ & $\dfrac{3y}{1+y}$\\[4pt]
\hline\hline
\end{tabular}
\end{center}
The HI entries are exact at fixed slope in the large-radius limit. They follow from $w'=0$, which fixes $\phi'$, and $\phi''=0$,
which fixes $w^2$; $\epsilon$ then follows from Eq.~\eqref{eq:w_def}, which gives
$\epsilon=(3-\epsilon)y$, i.e.\ $3-\epsilon=3/(1+y)$. At leading order in $y$ they reduce
to Eqs.~\eqref{eq:rev_attractor} and \eqref{eq:rev_H}. The HI branch exists only if
$w^2\ge0$, i.e.\ $s(1+y)\ge3L$, or
\begin{equation}
 s\;\ge\;s_c\equiv\frac{\sqrt{1+6L^2}-1}{L}=3L\Big(1-\tfrac32L^2+\dots\Big),
 \label{eq:sc}
\end{equation}
of which Eq.~\eqref{eq:rev_exist} is the leading-order form.

\begin{figure}[t]
\centering
\includegraphics[width=0.95\textwidth]{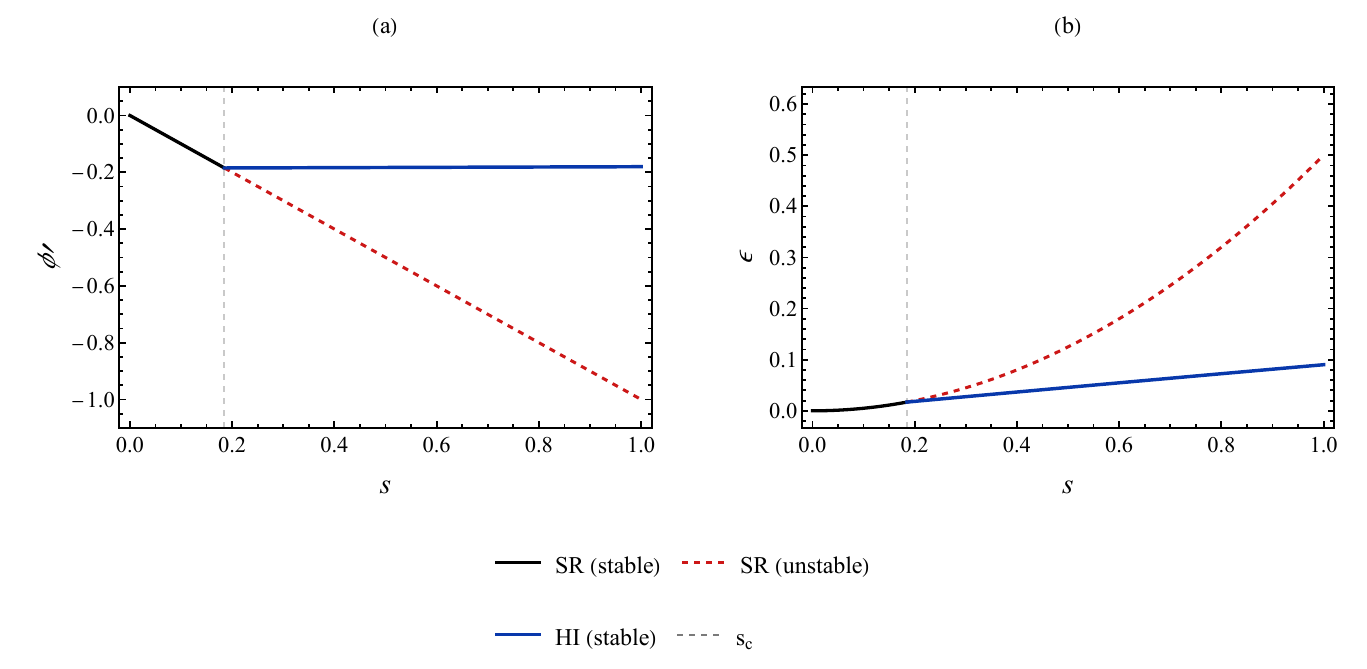}
\caption{Fixed points of Eqs.~\eqref{eq:phipp}--\eqref{eq:wp} as functions of the
logarithmic slope $s=V_{,\phi}/V$, for $L=0.062$: radial velocity $\phi'$ (left) and
$\epsilon$ (right). The SR branch (red) is stable for $s<s_c$ (solid) and unstable
for $s>s_c$ (dashed). The HI branch (blue) emerges from it at the bifurcation point
$s=s_c$, where the two branches coincide, and is stable. For $s>s_c$ the HI branch has
the smaller $\epsilon$, by the factor $R$ of Eq.~\eqref{eq:R}.}
\label{fig:bif}
\end{figure}

\paragraph*{Stability of the slow-roll branch.}
Perturbations of $\phi'$ about the SR point are damped by the Hubble friction
$-(3-\epsilon)\,\delta\phi'$, so its stability is decided by the angular direction.
Linearising Eq.~\eqref{eq:wp} about SR ($\phi'=-s$, $\epsilon=s^2/2$) gives
\begin{equation}
 w'=\Big(\frac sL-3+\frac{s^2}{2}\Big)\,w .
 \label{eq:wSR}
\end{equation}
The growth rate changes sign at $s/L+s^2/2=3$, which is exactly the condition
$s(1+y)=3L$: the SR point becomes unstable precisely where the HI branch appears.
Thus SR is stable for $s<s_c$ and unstable for $s>s_c$, while the HI point, which
exists only for $s>s_c$, is stable there. At $s=s_c$ the two branches coincide: there
$3-\epsilon_{{}_{\rm HI}}=s_c/L$, so $\phi'_{{}_{\rm HI}}=-s_c=\phi'_{{}_{\rm SR}}$ and
$\epsilon_{{}_{\rm HI}}=s_c^2/2=\epsilon_{{}_{\rm SR}}$. Because the equations are invariant under
$w\to-w$ ($\theta\to-\theta$), the HI branch consists of the pair $w=\pm w_*$. The two
attractors therefore exchange stability in a \emph{supercritical pitchfork bifurcation}
at $s=s_c\simeq3L$ (Fig.~\ref{fig:bif}).

\paragraph*{Stability of the hyperinflationary branches.}
At fixed slope and for $\phi\gg L$, the two velocity eigenvalues on either HI branch have negative real parts. As shown in Appendix~\ref{app:dynamics}, at leading order in $y=Ls/2$ they are
\begin{equation}
 \lambda_\pm\simeq\frac{-3\pm\sqrt{9-8w_*^2/L^2}}{2}.
 \label{eq:HIlocal}
\end{equation}
For $w_*^2/L^2>9/8$ at this order, the approach to HI is oscillatory. This accounts for the damped oscillations of $\phi'$ and $\epsilon$ during relaxation. The eigenvalues describe local relaxation at a given slope. The time at which a trajectory leaves the vicinity of SR also depends on its initial angular velocity.

\paragraph*{Entropic mass.}
The same slope controls the mass of the perturbations orthogonal to the radial
(SR) trajectory. On this path the turn rate vanishes, and every orthogonal direction has
\begin{equation}
 \frac{m_s^2}{H^2}=(3-\epsilon)\,s\,\frac{f_{,\phi}}{f}-\frac{2\epsilon}{L^2}
 \;\simeq\;\frac sL\Big(3-\frac sL\Big),
 \label{eq:ms}
\end{equation}
where the first term is the projection of the covariant Hessian of $V$ and the second
the field-space curvature contribution. With $\epsilon=s^2/2$ the exact expression
vanishes when $3-s^2/2=s/L$, again at $s=s_c$. For positive slopes the entropic mass squared is positive below $s_c$, vanishes at the bifurcation and becomes negative above it. This is no coincidence: on the
radial path a small angular velocity is itself an entropic perturbation, and
Eq.~\eqref{eq:wSR} is its superhorizon growth rate.

\paragraph*{Drop of $\epsilon$.}
For $s>s_c$ the HI attractor has the smaller $\epsilon$,
\begin{equation}
 R\equiv\frac{\epsilon_{{}_{\rm SR}}}{\epsilon_{{}_{\rm HI}}}=\frac{s\,(1+Ls/2)}{3L}\simeq\frac{s}{3L}
 \qquad(R\ge1\ \text{for}\ s\ge s_c),
 \label{eq:R}
\end{equation}
and its radial velocity is smaller in magnitude, $\phi'$ rising from $-s$ to
$-3L/(1+y)$. The ratio $R$ compares the two branches at a common slope. The actual change of $\epsilon$ also depends on the transient motion.

\section{Transition between the slow-roll and hyperinflation attractors}\label{sec:transition}

Section~\ref{sec:exchange} showed that the slow-roll (SR) and hyperinflation (HI) attractors
exchange stability at the critical slope $s=s_c$. Here we ask when, and how sharply, the
trajectory actually passes from one attractor to the other. We keep to a potential that
depends only on $\phi$ and to the reduced system~\eqref{eq:phipp}--\eqref{eq:wp}. As an
example we use $V\propto\tanh^2(\phi/\mu)$, whose logarithmic slope
\begin{equation}
 s(\phi)=\frac{4}{\mu\,\sinh(2\phi/\mu)}\;\simeq\;\frac{2}{\phi}\qquad(\phi\ll\mu)
 \label{eq:s_tanh}
\end{equation}
grows monotonically as $\phi$ decreases. No feature is built into $V(\phi)$: the
transition is a property of the dynamics, and the only property of the potential that
enters is $s(\phi)$. The consequences for the power spectrum are discussed in
Sec.~\ref{sec:transition_spectrum}.

\subsection{Delay: the departure is not at $s=s_c$}

Crossing $s_c$ makes the HI branch available, but does not by itself move the field. We
define the departure point $\phi_{\rm dep}$ operationally as the turning point of $\phi'$,
where $\phi''=0$ and $\phi'$ is most negative, $\phi'_{\rm dep}\simeq-s_{\rm dep}$
(Fig.~\ref{fig:background}, top right). Before this point $\phi''$ is slightly negative,
because $\phi'$ tracks $-s$, which keeps growing in magnitude. By Eq.~\eqref{eq:phipp},
$\phi''=0$ requires the centrifugal term $(f_{,\phi}/f)\,w^2\simeq w^2/L$ to cancel the
drift $s\,s_{,\phi}$ of the SR velocity, which fixes the angular velocity at departure,
\begin{equation}
 w_{\rm dep}^2\simeq L\,|s\,s_{,\phi}|_{\phi_{\rm dep}} .
 \label{eq:wdep}
\end{equation}
The \emph{delay} is $\phi_c-\phi_{\rm dep}$, where $s(\phi_c)=s_c$, or the corresponding
number of e-folds.

\begin{figure}[t]
\centering
\includegraphics[width=0.9\textwidth]{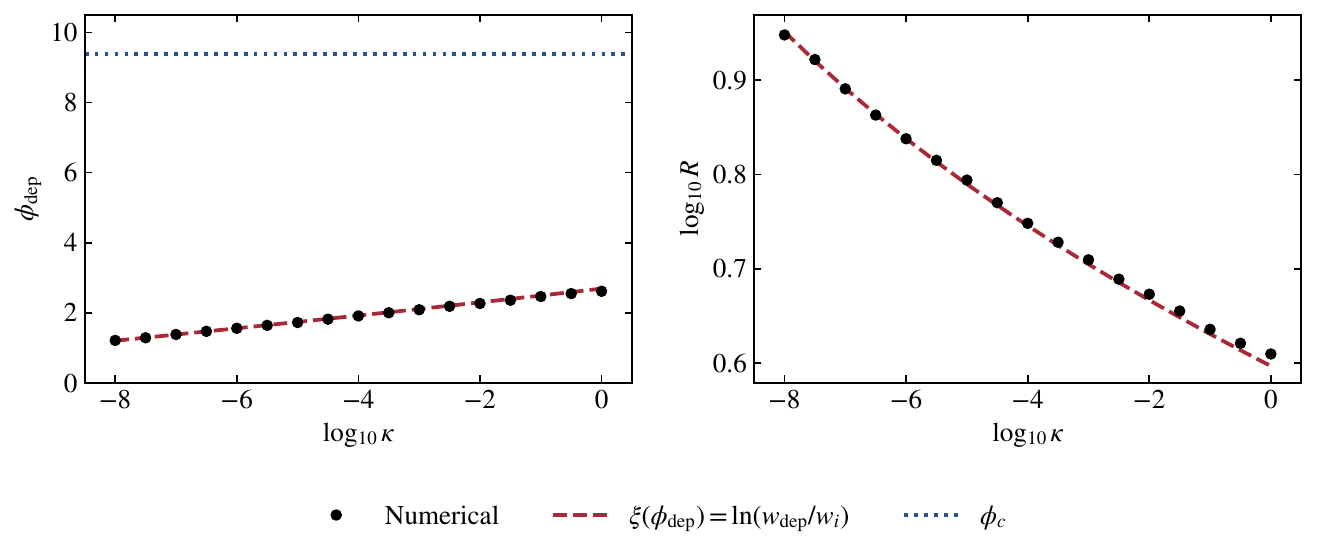}
\caption{Left: departure point $\phi_{\rm dep}$ as a function of the seed $\kappa$ for
$V\propto\tanh^2(\phi/\mu)$, $L=0.062$, $\mu=20$, $\phi_i=15.06$. Points: turning point of
$\phi'$ in the full numerical background. Line: the value of $\phi$ at which $\xi(\phi)$
reaches the right-hand side of Eq.~\eqref{eq:dep}. The dotted line marks $\phi_c$
($s=s_c$). Right: the strength $R\simeq s_{\rm dep}/3L$ of the feature (shown as $\log_{10}R$) as a function of
$\kappa$. A smaller seed delays the departure and gives a stronger feature.}
\label{fig:scan}
\end{figure}

On the SR path $\phi'=-s$, so $dN=-d\phi/s$, and Eq.~\eqref{eq:wp} with
$f_{,\phi}/f\simeq1/L$ integrates to
\begin{equation}
 \ln\frac{w(\phi)}{w_i}=\int_{\phi}^{\phi_i}\Big(\frac1L-\frac3{s(\tilde\phi)}\Big)d\tilde\phi
 \equiv\xi(\phi),
 \label{eq:Phi}
\end{equation}
where we have dropped the term $\int\epsilon\,dN$. Keeping it, with $\epsilon\simeq s^2/2$
on the SR path, would move the minimum of $w$ from $s=3L$ to exactly $s=s_c$. We
parametrise the initial angular velocity by the seed $\kappa\equiv w_i/|\phi'_i|$. For a
trajectory that starts on the SR attractor, $\phi'_i=-s(\phi_i)$, so $w_i=\kappa\,s(\phi_i)$,
i.e.\ $\theta'_i=\kappa\,s(\phi_i)/f(\phi_i)$, and
\begin{equation}
 w(\phi)=\kappa\,s(\phi_i)\,e^{\xi(\phi)} .
 \label{eq:wxi}
\end{equation}
The function $\xi(\phi)$ depends only on the potential, through $s(\phi)$; the seed only
shifts $\ln w$ by a constant. $\xi$ is not monotonic: its integrand is negative where
$s<3L$ and positive where $s>3L$. Since $s$ grows as $\phi$ decreases, $w$ first decays,
reaches its minimum at $\phi_c$ ($s\simeq3L$), and then grows
(Fig.~\ref{fig:background}, bottom right). Setting $w(\phi_{\rm dep})=w_{\rm dep}$ from
Eq.~\eqref{eq:wdep} gives the departure condition
\begin{equation}
 \xi(\phi_{\rm dep})=\ln\frac{\sqrt{L\,|s\,s_{,\phi}|_{\phi_{\rm dep}}}}{\kappa\,s(\phi_i)} .
 \label{eq:dep}
\end{equation}
The right-hand side depends on $\phi_{\rm dep}$ only weakly, logarithmically, so for each
$\kappa$ Eq.~\eqref{eq:dep} fixes $\phi_{\rm dep}$ as the point where $\xi$ reaches this
value. A smaller seed raises the right-hand side, so the required $\xi$ is reached later,
at smaller $\phi$: \emph{the smaller the seed, the longer the trajectory stays on the
unstable SR branch.} Figure~\ref{fig:scan} compares Eq.~\eqref{eq:dep} with the full
numerical background over eight decades of $\kappa$.

\subsection{Strength and position of the feature}

Just before the departure the radial velocity lags behind its SR value, because $s$ grows
quickly as $\phi$ decreases: from Eq.~\eqref{eq:phipp} with $\phi''\simeq s\,s_{,\phi}$,
\begin{equation}
 \phi'+s\simeq-\frac{s\,s_{,\phi}}{3-\epsilon}.
 \label{eq:lag}
\end{equation}
For the $\tanh^2$ model, $s_{,\phi}\simeq-s^2/2$, so
$\phi'/(-s)\simeq1-s^2/[2(3-\epsilon)]$. This gives $0.90$ at $s_{\rm dep}\simeq0.76$
($\kappa=1$), in agreement with the numerical value $\phi'_{\rm dep}/(-s_{\rm dep})\simeq0.91$.
Correspondingly $\epsilon_{\rm dep}$ is about $16\%$ below $s_{\rm dep}^2/2$. On the HI
branch at the same slope, $\epsilon_{{}_{\rm HI}}\simeq\frac32Ls_{\rm dep}$. We measure the
strength of the feature by the ratio of the two branches at the departure slope,
Eq.~\eqref{eq:R} evaluated at $s=s_{\rm dep}$,
\begin{equation}
 R=\frac{\epsilon_{{}_{\rm SR}}(s_{\rm dep})}{\epsilon_{{}_{\rm HI}}(s_{\rm dep})}\simeq\frac{s_{\rm dep}}{3L},
 \label{eq:Rdep}
\end{equation}
i.e.\ by the overshoot of $s$ above $3L$ at departure. $R$ is fixed by the delay, and
therefore by the seed: smaller seeds give larger $R$ (Fig.~\ref{fig:scan}, right).
$R$ is a measure of the strength, not the realised drop of $\epsilon$ (Fig.~\ref{fig:seed}).
The first dip overshoots the HI value and can be much deeper than $1/R$, while the
plateau reached after the oscillations lies above $\epsilon_{\rm dep}/R$, because
$\epsilon_{\rm dep}<\epsilon_{{}_{\rm SR}}(s_{\rm dep})$ and $s$ keeps growing during the
relaxation.

\begin{figure}[tbp]
\centering
\includegraphics[width=0.9\textwidth]{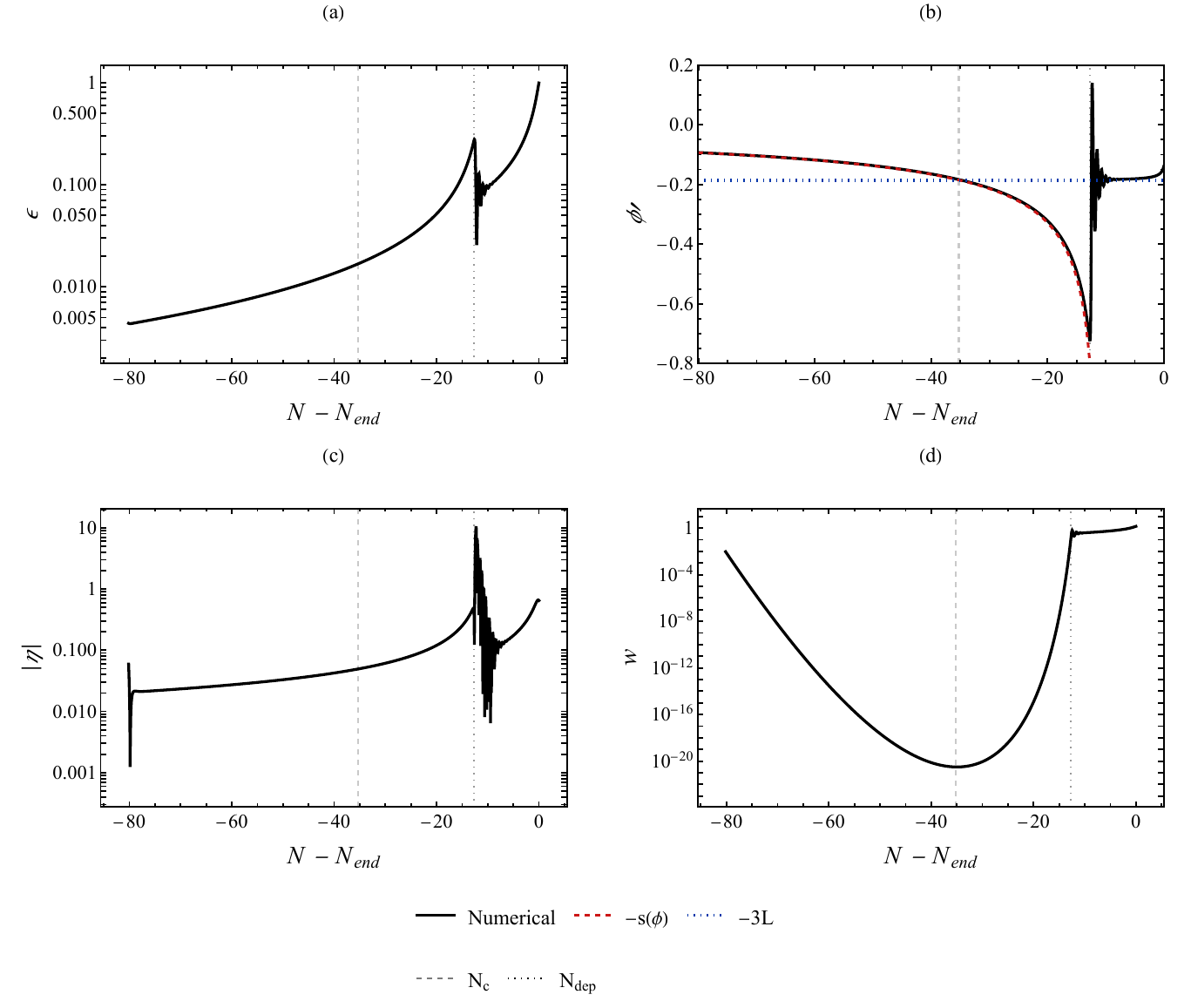}
\caption{Background evolution through the SR$\to$HI transition for
$V\propto\tanh^2(\phi/\mu)$ with $L=0.062$, $\mu=20$, $\phi_i=15.06$ and $\kappa=1$
(as in Fig.~\ref{fig:scan}), plotted against $N-N_{\rm end}$.
\emph{Top left:} $\log\epsilon$. \emph{Bottom left:} $\log|\eta|$, $\eta=\epsilon'/\epsilon$.
\emph{Top right:} radial velocity $\phi'$ (blue), compared with the SR value $-s(\phi)$
(green dashed) and the HI value $-3L$ (red dotted).
\emph{Bottom right:} angular velocity $w=f\theta'$ (logarithmic axis).
The grey dashed line marks $N_c$, where $s$ crosses $s_c\simeq3L$ and the SR attractor
becomes unstable; the black dashed line marks $N_{\rm dep}$, where the trajectory actually
leaves it. Before $N_c$ the system sits on the SR attractor: $\phi'\simeq-s$, $w$ decays
by about 18 orders of magnitude, and $\epsilon$ grows smoothly with $s$. After $N_c$, $w$
grows but is still exponentially small, so the trajectory stays on the now unstable SR
branch for about 25 more e-folds, while $|\phi'|\simeq s$ grows well beyond $3L$. It
departs only when $w$ has grown enough for the centrifugal force to balance the drift of
the SR velocity [Eq.~\eqref{eq:wdep}], and then relaxes onto the HI attractor,
$\phi'\to-(3-\epsilon)L$, with damped oscillations in $\epsilon$, $\eta$ and $\phi'$. The
delay $N_{\rm dep}-N_c$ is set by how far $w$ decayed before the bifurcation.}
\label{fig:background}
\end{figure}

\begin{figure}[tbp]
\centering
\includegraphics[width=0.9\textwidth]{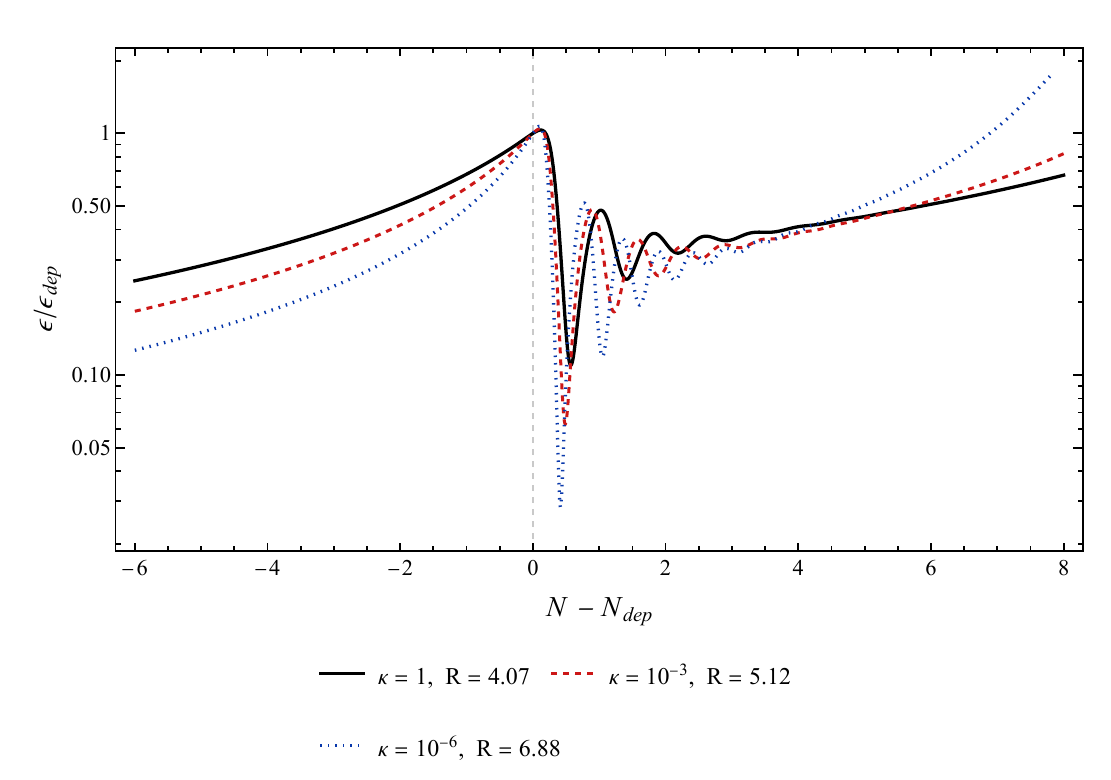}
\caption{$\epsilon$ normalised to its value at the departure from the SR attractor,
$\epsilon/\epsilon(N_{\rm dep})$, as a function of $N-N_{\rm dep}$, for seeds
$\kappa=1,\,10^{-3},\,10^{-6}$ (blue, red, green), for which $R\simeq s_{\rm dep}/3L=4.07,\,5.12,\,6.88$
[Eq.~\eqref{eq:Rdep}]. Before $N_{\rm dep}$ the system is on the SR branch and $\epsilon$
rises smoothly. The departure produces a sharp drop of $\epsilon$, followed by damped
oscillations lasting about $3$ e-folds, after which $\epsilon$ follows the HI branch and
grows slowly towards the end of inflation. A smaller seed (larger $R$) gives a deeper
first dip, down to $\epsilon/\epsilon(N_{\rm dep})\simeq0.03$ for $\kappa=10^{-6}$, well
below $1/R$, and larger oscillations. After the oscillations the three curves nearly
coincide, at $\epsilon/\epsilon(N_{\rm dep})\simeq0.4$: the \emph{relative} drop is almost
independent of $\kappa$, while $\epsilon$ itself, $\epsilon_{{}_{\rm HI}}\simeq\frac32Ls$, is
larger for smaller seeds, which depart later at larger $s$.}
\label{fig:seed}
\end{figure}

Because $\phi'\simeq-3L$ on the HI branch, the number of e-folds left after the departure
is $N_f\simeq(\phi_{\rm dep}-\phi_{\rm end})/3L$. For the $\tanh^2$ model, inflation ends at
$Ls\simeq1$, i.e.\ $\phi_{\rm end}\simeq2L$ by Eq.~\eqref{eq:s_tanh}, so
$\phi_{\rm dep}\simeq(3N_f+2)L$ and
\begin{equation}
 R\simeq\frac{2}{3L\,\phi_{\rm dep}}\simeq\frac{2}{3L^2(3N_f+2)} .
 \label{eq:RNf}
\end{equation}
For $L=0.062$ and $\kappa=1$ ($R\simeq4.1$) this gives $N_f\simeq13$, consistent with
Fig.~\ref{fig:background}. Thus, for a given smooth potential, \emph{strong features lie
close to the end of inflation, and a feature far from the end is weak.} This is the price
of obtaining the feature from the transition alone, and it motivates the two-step
potential of Sec.~\ref{sec:transition_spectrum}.

\section{Linear perturbations}\label{sec:perturbations}
We now study how the exchange of stability between the two background attractors affects
the scalar perturbations. We work in spatially flat gauge, where the gauge-invariant
Mukhanov--Sasaki variables coincide, at linear order, with the field fluctuations,
$Q^a=\delta\Phi^a$. They obey
\begin{equation}
\mathcal D_t^2Q^a+3H\mathcal D_tQ^a+\Big[\frac{k^2}{a^2}\delta^a{}_b+\mathcal M^a{}_b\Big]Q^b=0,
\label{eq:MS}
\end{equation}
where $\mathcal D_tQ^a=\dot Q^a+\Gamma^a_{bc}\dot\Phi^bQ^c$ and the mass matrix is
\begin{equation}
\mathcal M^a{}_b=V^a{}_{;b}-R^a{}_{cdb}\dot\Phi^c\dot\Phi^d
+\Big[(3-\epsilon)\dot\Phi^a\dot\Phi_b+\frac{\dot\Phi^aV_{,b}+V^{,a}\dot\Phi_b}{H}\Big].
\label{eq:massmatrix}
\end{equation}
Field-space indices are raised and lowered with $G_{ab}$. The last term is the backreaction of
the metric perturbations. With $f=L\sinh(\phi/L)$, the non-vanishing connection coefficients are
$\Gamma^\phi_{\theta\theta}=-ff_{,\phi}$ and $\Gamma^\theta_{\phi\theta}=\Gamma^\theta_{\theta\phi}=f_{,\phi}/f$.
Since field space has constant curvature $-1/L^2$, the curvature term is
\begin{equation}
-R^a{}_{cdb}\dot\Phi^c\dot\Phi^d=-\frac{\dot l^2}{L^2}\big(\delta^a{}_b-T^aT_b\big)
=-\frac{\dot l^2}{L^2}\,N^aN_b ,
\label{eq:curvterm}
\end{equation}
where $\dot l^2\equiv G_{ab}\dot\Phi^a\dot\Phi^b=\dot\phi^2+f^2\dot\theta^2=2\epsilon H^2$,
and $T^a$, $N^a$ are the unit tangent and normal vectors defined below. The curvature does not
affect the adiabatic direction and lowers the squared mass of the entropic one by
$\dot l^2/L^2$; this is the geometric destabilization characteristic of negatively curved field
spaces.

\subsection{Adiabatic--entropic decomposition}\label{sec:adiabatic_entropic}
For the fields $(\phi,\theta)$, with $G_{\phi\phi}=1$ and $G_{\theta\theta}=f^2$, the unit
tangent and normal vectors to the background trajectory are
\begin{equation}
T^a=\frac{(\dot\phi,\dot\theta)}{\dot l},\qquad
N^a=\Big(-\frac{f\dot\theta}{\dot l},\ \frac{\dot\phi}{f\dot l}\Big).
\end{equation}
Writing $Q_\phi\equiv Q^\phi$ and $Q_\theta\equiv Q^\theta$ for the coordinate components, the
adiabatic and entropic (isocurvature) perturbations are the projections $Q_l=T_aQ^a$ and
$\delta s=N_aQ^a$~\cite{GordonWandsBassettMaartens2001,GrootNibbelinkVanTent2002},
\begin{equation}
Q_l=\frac{\dot\phi\,Q_\phi+f^2\dot\theta\,Q_\theta}{\dot l},\qquad
\delta s=\frac{f}{\dot l}\big(-\dot\theta\,Q_\phi+\dot\phi\,Q_\theta\big).
\end{equation}
With $V_l\equiv T^aV_{,a}$ and $V_N\equiv N^aV_{,a}$, the background equation projected on the
tangent direction is $\ddot l+3H\dot l+V_l=0$. The turn rate, defined by
$\mathcal D_tT^a=-\Omega N^a$, is fixed on-shell by the normal projection,
\begin{equation}
\Omega=-\frac{V_N}{\dot l}=\frac{f}{\dot l^{2}}\Big(\dot\theta\,V_{,\phi}-\frac{\dot\phi}{f^2}V_{,\theta}\Big)
=\frac{f\dot\theta\,V_{,\phi}}{\dot l^{2}} \,.
\label{eq:Omega}
\end{equation}
where, in obtaining the last equality, we have assumed that $V=V(\phi)$. We also need the projections of the covariant Hessian,
\begin{equation}
V_{ll}=T^aT^bV_{;ab},\qquad V_{NN}=N^aN^bV_{;ab},
\end{equation}
which for $V=V(\phi)$ contain the connection term $V_{;\theta\theta}=ff_{,\phi}V_{,\phi}$.
Projecting Eq.~\eqref{eq:MS} on $T^a$ and $N^a$, and using $\ddot l+3H\dot l+V_l=0$ and
$\dot l\,\Omega=-V_N$, gives
\begin{align}
&\ddot Q_l+3H\dot Q_l+\Big[\frac{k^2}{a^2}+V_{ll}-\Omega^2+\Big(3\dot l^2+\frac{2\dot l V_l}{H}-\frac{\dot l^4}{2H^2}\Big)\Big]Q_l\notag\\
&\qquad=2\Omega\,\dot{\delta s}+2\Big[\dot\Omega+\Omega\Big(\frac{\dot l^2}{2 H}-\frac{V_l}{\dot l}\Big)\Big]\delta s,
\label{eq:Qlt}\\[2mm]
&\ddot{\delta s}+3H\dot{\delta s}+\Big[\frac{k^2}{a^2}+V_{NN}-\frac{\dot l^2}{L^2}-\Omega^2\Big]\delta s\notag\\
&\qquad=-2\Omega\,\dot Q_l-2\Omega\Big(3H+\frac{V_l}{\dot l}-\frac{\dot l^2}{2 H}\Big)Q_l.
\label{eq:Qst}
\end{align}
The turn rate couples the two modes; for $\Omega=0$ they decouple and $\delta s$ has the mass of
Eq.~\eqref{eq:ms}. The curvature and isocurvature perturbations are
\begin{equation}
\Rcal=-\frac{H}{\dot l}\,Q_l,\qquad \mathcal{S}=-\frac{H}{\dot l}\,\delta s ,
\label{eq:R&S}
\end{equation}
and the scalar spectral index is $n_s-1=\dd\ln\Pcal_\Rcal/\dd\ln k$.

\subsection{Numerical implementation}\label{sec:numerics}
We use $N=\ln a$ as the time variable and set $\Mp=1$ unless stated otherwise. For the background
we integrate Eqs.~\eqref{eq:phipp}--\eqref{eq:wp} and reconstruct $H^2=V/(3-\epsilon)$. For each
$k$ we evolve two independent solutions of Eq.~\eqref{eq:MS}, integrated together with the
background, and project them on the tangent and normal directions.

We work in the orthonormal field frame, $U=(Q_\phi,fQ_\theta)^{\rm T}$. Let $P$ denote the
orthonormal components of the covariant derivative $\mathcal D_NQ$,
\begin{equation}
P=U'+\frac{f_{,\phi}}{f}\,w\,(-U_2,\,U_1)^{\rm T}.
\label{eq:Pdef}
\end{equation}
At $Z_{\rm BD}\equiv k/(a_{\rm BD}H_{\rm BD})\gg1$ the leading Bunch--Davies initial conditions,
up to a common phase, are
\begin{align}
 U^{(i)}_{\rm BD}&=\frac{e_i}{a_{\rm BD}\sqrt{2k}},\qquad
 e_1=\binom{1}{0},\quad e_2=\binom{0}{1},\notag\\
 P^{(i)}_{\rm BD}&=-(1+\mathrm i Z_{\rm BD})\,U^{(i)}_{\rm BD},
 \qquad i=1,2.\label{eq:BD}
\end{align}
The initial data must be imposed on $P$ rather than on $U'$, because the orthonormal frame rotates
along the trajectory: Eq.~\eqref{eq:Pdef} gives the partner component an initial velocity
$\mp(f_{,\phi}/f)\,w\,U$. Omitting it introduces an error of order $(f_{,\phi}/f)w/Z_{\rm BD}$ in
the spectrum, about $2\%$ on the HI attractor for $Z_{\rm BD}=100$. Each run $i=1,2$ yields a pair
$(Q_l^{(i)},\delta s^{(i)})$. Since the two runs correspond to independent quantum degrees of
freedom, their contributions are added incoherently,
\begin{equation}
\Pcal_\Rcal(k)=\frac{k^3}{2\pi^2}\sum_{i=1}^{2}\Big|\frac{H}{\dot l}Q_l^{(i)}\Big|^2,\qquad
\Pcal_{\mathcal S}(k)=\frac{k^3}{2\pi^2}\sum_{i=1}^{2}\Big|\frac{H}{\dot l}\delta s^{(i)}\Big|^2.
\end{equation}

\subsection{Hyperinflation with a quadratic potential}\label{sec:quadratic}
\begin{figure}[tbp]
    \centering
    \includegraphics[width=\linewidth]{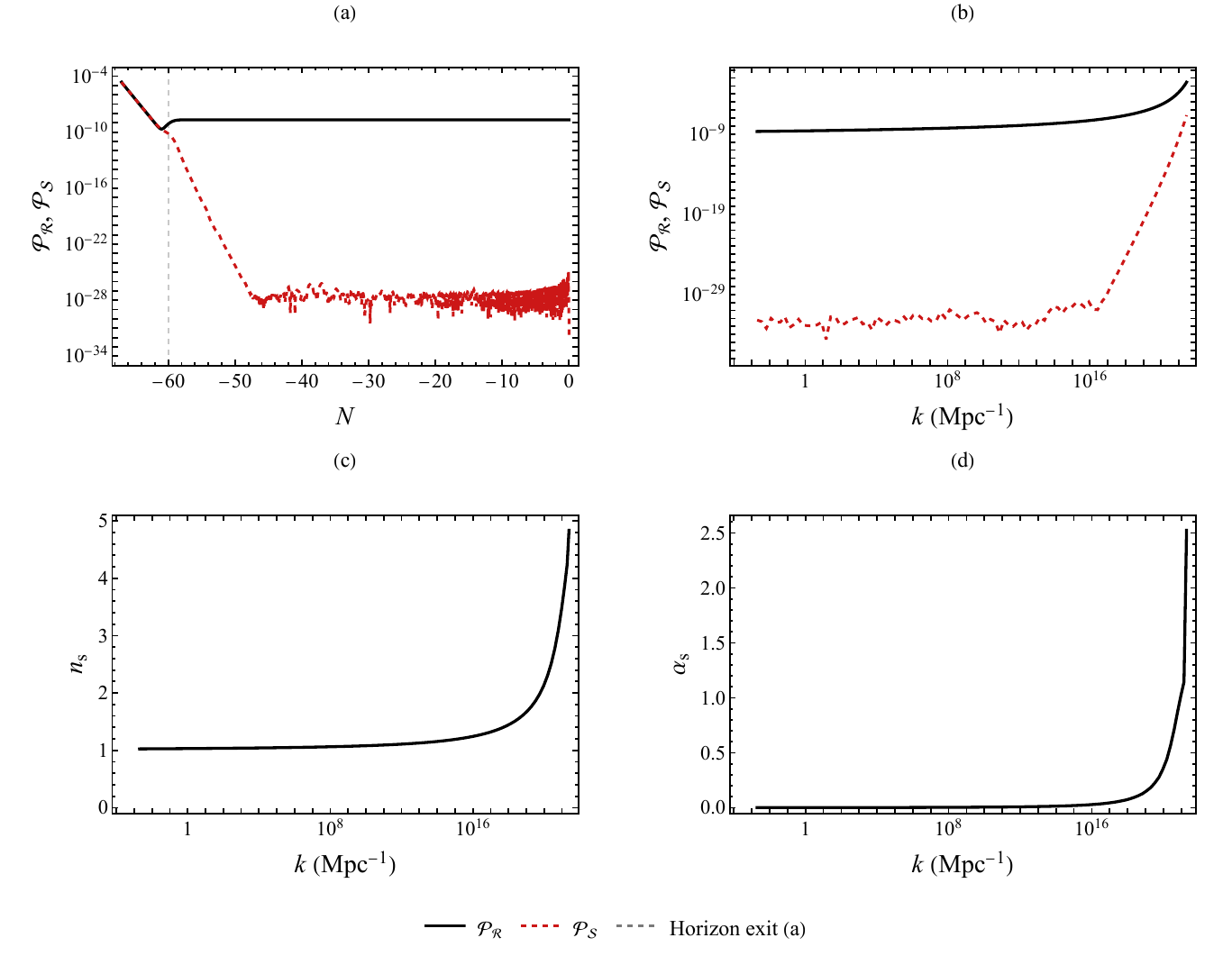}
    \caption{Power spectra for two-field hyperinflation with $V=\tfrac12 m^2\phi^2$ on the
field space $ds^2=d\phi^2+L^2\sinh^2(\phi/L)\,d\theta^2$, with $L=0.05$ and
$m=1.27\times10^{-6}$. The background starts $70$ e-folds before the end of inflation at
$\phi_i=210\,L=10.5$, $\theta_i=\pi/2$, $\phi'_i=-3L$, with $\theta'_i$ at the
hyperinflation (HI) fixed point.
\emph{Top left:} curvature (black, $\mathcal P_{\mathcal R}$) and isocurvature (red,
$\mathcal P_{\mathcal S}$) power spectra as functions of $N$ for the mode that exits the horizon
$60$ e-folds before the end of inflation. After the horizon-exit transient
$\mathcal P_{\mathcal R}$ is constant, while $\mathcal P_{\mathcal S}$ stays below it, decays
slowly and drops close to the end of inflation.
\emph{Top right:} $\mathcal P_{\mathcal R}$ (black) and $\mathcal P_{\mathcal S}$ (red) at the
end of inflation as functions of the comoving wavenumber $k$ (in $\mathrm{Mpc}^{-1}$); both are
blue-tilted.
\emph{Bottom:} spectral index $n_s(k)$ (left) and running $\alpha(k)=dn_s/d\ln k$ (right).
Both are close to their CMB values ($n_s\simeq1.025$) for the longest modes and grow rapidly for
the modes that exit last, as $\epsilon$ increases towards the end of inflation.}
    \label{fig:PRPS-N-k-ns-al}
\end{figure}

As a benchmark without a bifurcation we consider $V=m^2\phi^2/2$
\cite{MizunoMukohyama2017,BjorkmoMarsh2019}. Figure~\ref{fig:PRPS-N-k-ns-al} shows the evolution
of the mode that exits the horizon $60$ e-folds before the end of inflation, together with the
scale dependence of the spectra, the spectral index and its running. The curvature spectrum is
blue on CMB scales.

\paragraph{Tensor-to-scalar ratio and the consistency relation.}
Tensor modes feel only the spacetime metric, so at leading order
$\mathcal P_t=2H_*^2/(\pi^2)$, where the star denotes horizon exit. The tensor-to-scalar
ratio is $r=\mathcal P_t/\mathcal P_{\mathcal R,f}$, with $\mathcal P_{\mathcal R,f}$ evaluated
after the sourcing of the curvature perturbation has ceased. Defining the scalar amplification
\begin{equation}
 \mathcal E\equiv\frac{\mathcal P_{\mathcal R,f}}{H_*^2/(8\pi^2 \epsilon_*)},
 \qquad\text{we find}\qquad r\simeq\frac{16\epsilon_*}{\mathcal E}\simeq-\frac{8n_t}{\mathcal E},
\end{equation}
using $n_t\simeq-2\epsilon_*$: the single-field consistency relation is violated by the factor
$\mathcal E$. With $\epsilon_*\simeq0.0167$ and $\mathcal E\simeq130$,
\begin{equation}
 r\simeq2.1\times10^{-3}\qquad(\text{compared with }16\epsilon_*\simeq0.27),
\end{equation}
which lies well below the bounds of Refs.~\cite{BK18,Tristram2022r,Balkenhol2025}. The blue tilt,
$n_s\simeq1.025$, nevertheless remains in tension with the CMB data.

\subsection{Impact of the bifurcation on the power spectrum}
\label{sec:bifurcation_spectrum}

We now turn to the effect of a transition between the two attractors on the scalar spectrum. As
discussed in Sec.~\ref{sec:transition}, the angular velocity at the exchange of stability
determines how long the trajectory stays close to the SR solution before it is captured by the HI
attractor. A fluctuation of the angular velocity therefore produces a fluctuation of the local
duration of inflation. We first quantify this effect with the $\delta N$ formalism and then
construct a model in which the enhancement is localized on scales relevant for primordial black
hole formation.

\subsubsection{$\delta N$ analysis of the transition}
\label{sec:deltaN_transition}

On super-horizon scales, where spatial gradients can be neglected, each patch evolves as a
separate FLRW universe. The curvature perturbation on a final uniform-density slice is then the
perturbation of the number of e-folds from an initial spatially flat slice to that final slice
\cite{SasakiStewart1996,LythMalikSasaki2005}. Denoting this number by $\mathcal N$, to distinguish
it from the time variable $N=\ln a$, we have to linear order
$\zeta_f=\delta\mathcal N=\mathcal N_{,I}\,\delta X_{\rm in}^I$, where $X_{\rm in}^I$ are the
independent data on the initial slice. The subscript ``in'' refers to a flat slice taken after
horizon exit of the mode under consideration (not to the start of the background integration).

During the SR phase the radial velocity, $\phi'\simeq-s(\phi)$, after a short transient, is fixed by the slowly evolving variables, so that it carries no
independent initial data. Since $\theta$ is cyclic, its value does not
affect the expansion, but its velocity does, even when its contribution to the energy density is
negligible. We therefore take $X_{\rm in}^I=(\phi_{\rm in},w_{\rm in})$, with $w=f\theta'$, for a
non-vanishing angular seed, chosen positive.

\paragraph{Seed dependence.}
With $u\equiv f^2\theta'=fw$ we have $u'=-(3-\epsilon)u$, i.e.\ $J\equiv a^3Hu=a^3f^2\dot\theta$
is conserved. Equating $J$ on the two slices gives
\begin{equation}
    \mathcal N=\frac13\ln\frac{f(\phi_{\rm in})\,w_{\rm in} H_{\rm in}}{u_f H_f}.
    \label{eq:dN_charge}
\end{equation}
On the final uniform-density slice $H_f$ is fixed, and if the trajectories in neighboring patches
have converged to the same HI attractor, the final density also fixes $u_f$. Consequently,
\begin{equation}
    \left.\frac{\partial\mathcal N}{\partial\ln w_{\rm in}}\right|_{\phi_{\rm in}}
    \simeq\frac13,\qquad
    \left.\frac{\partial\mathcal N}{\partial\phi_{\rm in}}\right|_{w_{\rm in}}
    =\frac13\left(\frac{f_{,\phi}}{f}+\partial_\phi\ln H\right)_{\rm in} ,
    \label{eq:dN_derivs}
\end{equation}
where $\partial_\phi\ln H$ is taken at fixed $w_{\rm in}$ and includes the dependence of
$\epsilon_{\rm in}$ on $\phi_{\rm in}$ through $\phi'_{\rm in}\simeq-s(\phi_{\rm in})$.\footnote{At
fixed $\phi_{\rm in}$ and $\phi'_{\rm in}$, the Friedmann equation $H^2=V/(3-\epsilon)$ with
$\epsilon=(\phi'^2+w^2)/2$ gives
$\partial\mathcal N/\partial\ln w_{\rm in}=\tfrac13[1+w_{\rm in}^2/(2(3-\epsilon_{\rm in}))]$; the
correction is negligible for the small angular velocities of interest here.}
The factor $1/3$ reflects the dilution of $Hu$ as $a^{-3}$. To this order, the response to a
fractional change of the seed is independent of the potential and of the delay and strength of the
transition. If inflation ends before the trajectory is captured by the HI attractor, the variation
of $u_f$ in Eq.~\eqref{eq:dN_charge} must be retained.

\paragraph{Curvature perturbation.}
Equation~\eqref{eq:dN_derivs} gives
\begin{equation}
    \zeta_f\simeq\frac13\left[
    \left(\frac{f_{,\phi}}{f}+\partial_\phi\ln H\right)_{\rm in}
    \delta\phi_{\rm in}+\frac{\delta w_{\rm in}}{w_{\rm in}}\right].
    \label{eq:zeta_dN}
\end{equation}
The same result can be expressed directly in terms of the field perturbations. We assume that the
decaying shear is negligible and that the final HI trajectory is adiabatic, so that the final
spectra of $\zeta$ and $\Rcal$ coincide. On a flat slice the local volume is unperturbed, so to
leading order in gradients $\delta\ln J=\delta\ln(uH)$. In flat gauge let $Q_\phi$ and
$q_\theta\equiv fQ_\theta$ be the orthonormal field perturbations. The momentum constraint gives
the lapse perturbation $A=(\phi'Q_\phi+wq_\theta)/2$, and perturbing $uH=f^2\dot\theta$
gives a contribution $-A$ from the proper-time derivative of $\theta$. With
$fQ_\theta'=q_\theta'-(f_{,\phi}/f)\phi'q_\theta$ we find
\begin{equation}
    \mathcal Q\equiv\delta\ln(uH)
    =2\frac{f_{,\phi}}{f}Q_\phi
    +\frac{q_\theta'-(f_{,\phi}/f)\phi'q_\theta}{w}
    -\frac{\phi'Q_\phi+wq_\theta}{2},
    \qquad \zeta_f=\frac{\mathcal Q_{\rm in}}{3}.
    \label{eq:Qcons}
\end{equation}
The conserved angular-momentum perturbation on a flat super-horizon slice therefore determines the
\emph{final} curvature perturbation, even though the comoving curvature perturbation can still
evolve during the transition.

\paragraph{Closed-form spectrum.}
Consider modes that exit the horizon on the SR plateau, where $w\ll L$, $\phi\gg L$ and
$\epsilon\ll1$. In the rest of this section $x\equiv s/L$ denotes the normalized slope shown in
Fig.~\ref{fig:potential_slope} \footnote{We have set $\Mp=1$.}.
We first take $x$ to be approximately constant while the mode crosses the horizon and approaches its
long-wavelength solution. For comparable amplitudes of $Q_\phi$ and $q_\theta$, the radial terms
in Eq.~\eqref{eq:Qcons} are then suppressed by $w/L$ relative to the angular term, unless the two
terms in its numerator nearly cancel.

To leading order in the angular velocity, $q_\theta$ evolves as a spectator field with
$m_s^2/H^2\simeq x(3-x)$, whose two super-horizon solutions are $\propto\ee^{-xN}$ and
$\ee^{(x-3)N}$. For $x>3/2$ the latter dominates after the transient and evolves exactly like $w$
[Eq.~\eqref{eq:wp}]. Using $f_{,\phi}/f\simeq1/L$ and $\phi'\simeq-s$,
\begin{equation}
    \zeta_f\simeq\frac{q_\theta'+xq_\theta}{3w}
    \simeq\frac{2x-3}{3}\frac{q_\theta}{w},
    \label{eq:dN_angular}
\end{equation}
so for $3/2<x<3$ both $q_\theta$ and $w$ decay while their ratio approaches a constant. For
$x\leq3/2$ the decaying solution is no longer subdominant and this argument fails.

Up to a phase, the Bunch--Davies solution is
$q_{\theta,k}=(\sqrt{\pi}/2)H(-\tau)^{3/2}H_\nu^{(1)}(-k\tau)$, with $\tau$ the conformal time and
$\nu=\sqrt{9/4-m_s^2/H^2}\simeq x-3/2$. With $Z\equiv k/(aH)\simeq-k\tau$, and horizon exit at
$k=a_kH_k$, the small-argument limit of the Hankel function gives
\begin{equation}
    \mathcal P_{q_\theta}(k,N)\simeq
    \left(\frac{H_k}{2\pi}\right)^2
    \frac{2^{2\nu-1}\Gamma^2(\nu)}{\pi}\,Z^{3-2\nu},
    \qquad Z\ll1 .
    \label{eq:dN_qpower}
\end{equation}
Since $w^2\simeq w_k^2Z^{6-2y}=w_k^2Z^{3-2\nu}$, the time dependence cancels in
Eq.~\eqref{eq:dN_angular}, and in terms of background quantities at horizon exit
\begin{equation}
    \mathcal P_\zeta(k)\simeq
    \left(\frac{H_k}{2\pi}\right)^2
    \frac{(2x_k-3)^2}{9w_k^2}\,
    \frac{2^{2\nu_k-1}\Gamma^2(\nu_k)}{\pi},
    \qquad \nu_k=x_k-\frac32 .
    \label{eq:Pzeta_closed}
\end{equation}
At $x_k=3$ this reduces to $(H_k/2\pi w_k)^2$. On a plateau with $3/2<x<3$, successive modes exit
with exponentially smaller $w_k$, and Eq.~\eqref{eq:Pzeta_closed} gives
$\mathcal P_\zeta\propto k^{2(3-x)}$, up to corrections of order $\epsilon$ from the variation of
$H$ and of $w$. The recovery of $w$ after the second bifurcation limits the enhancement; its
minimum alone, however, fixes neither the position nor the height of the peak.

\paragraph{Beyond the constant-slope approximation.}
Across a step the radial velocity takes a finite time to adjust to the changing slope. We
therefore introduce
\begin{equation}
    b\equiv-\frac{f'}{f}=-\frac{f_{,\phi}}{f}\phi',
    \qquad \frac{w'}{w}=b-3+\epsilon ,
    \label{eq:dN_b}
\end{equation}
which equals $x$ on the SR attractor. For $\phi\gg L$, Eq.~\eqref{eq:phipp} gives
$b'\simeq(3-\epsilon)(x-b)-w^2/L^2$, so $b$ relaxes towards $x$ on the SR plateau but can differ
appreciably from it across a step, even when $w\ll L$.

Keeping the time dependence of the background, but neglecting the coupling of the angular
perturbation to the radial and metric perturbations, the angular equation is
$\frac{\dd}{\dd t}(a^3f^2\dot Q_{\theta,k})+af^2k^2Q_{\theta,k}=0$. For $q_{\theta,k}=fQ_{\theta,k}$
this becomes
\begin{equation}
    q_{\theta,k}''+(3-\epsilon)q_{\theta,k}'
    +\left[Z^2+b(3-\epsilon-b)+b'\right]q_{\theta,k}=0 ,
    \label{eq:dN_qvary}
\end{equation}
where the mass term comes entirely from the time dependence of $f$. In the constant-slope SR limit,
$b=x$, it reduces to the mass used in Eq.~\eqref{eq:dN_qpower}.

Equation~\eqref{eq:Qcons} suggests evolving its angular contribution directly. Defining
\begin{equation}
    D_k\equiv\frac{q_{\theta,k}'+bq_{\theta,k}}{w}=\frac{Q_{\theta,k}'}{\theta'},
    \qquad D_k'=-Z^2\frac{q_{\theta,k}}{w},
    \label{eq:dN_D}
\end{equation}
where the second relation follows from Eqs.~\eqref{eq:dN_b} and~\eqref{eq:dN_qvary}, and
differentiating once more with $Z'=-(1-\epsilon)Z$, we obtain
\begin{equation}
    D_k''+(2b-1-\epsilon)D_k'+Z^2D_k=0 .
    \label{eq:dN_transfer}
\end{equation}
No further approximation enters this step. For $Z\ll1$ the solution approaches a constant as the
transient in $D_k'$ decays, provided $2b-1-\epsilon>0$. If the angular term dominates
Eq.~\eqref{eq:Qcons} on such a slice, $\zeta_f=D_k/3$ and
\begin{equation}
    \mathcal P_\zeta(k)\simeq
    \frac{k^3}{18\pi^2}|D_k|^2 .
    \label{eq:dN_final}
\end{equation}
This separates the evolution through horizon crossing from the subsequent conversion into the final
curvature perturbation.

To solve Eq.~\eqref{eq:dN_transfer} semi-analytically, we divide the evolution into short intervals
and hold $b$ and $\epsilon$ at their midpoint values within each. With $g_j=1-\epsilon_j$,
$z=Z/g_j$ and $\rho_j=(2b_j-1-\epsilon_j)/(2g_j)$, the solution in interval $j$ is
\begin{equation}
    D_k=z^{\rho_j}\left[A_j J_{\rho_j}(z)+B_j Y_{\rho_j}(z)\right],
    \label{eq:dN_piecewise}
\end{equation}
and $D_k$ and $D_k'$ are matched at the interval boundaries. Deep inside the horizon the
Bunch--Davies conditions $q_{\theta,k}\simeq\ee^{-ik\tau}/(a\sqrt{2k})$ and
$q_{\theta,k}'\simeq-(1+iZ)q_{\theta,k}$ fix both initial data in Eq.~\eqref{eq:dN_D}. For constant
$b=x$ and negligible $\epsilon$, $\rho=x-1/2=\nu+1$, and the small-$z$ limit reproduces
Eq.~\eqref{eq:Pzeta_closed} by virtue of $\Gamma(\nu+1)=\nu\Gamma(\nu)$.

\subsubsection{Power spectrum across a slow-roll--hyperinflation transition: a model for
primordial black hole production}
\label{sec:transition_spectrum}

For the potential $V\propto\tanh^2(\phi/\mu)$ considered
in Sec.~\ref{sec:transition}, the trajectory initially
follows the SR attractor and is subsequently captured
by the HI attractor. Although this transition provides
an efficient mechanism for amplifying curvature
perturbations, the resulting spectrum is strongly
blue on large scales and, once normalised to the
observed CMB amplitude, reaches the nonlinear regime
on small scales.

\begin{figure}[t]
    \centering
    \safeincludegraphics[width=0.9\textwidth]
    {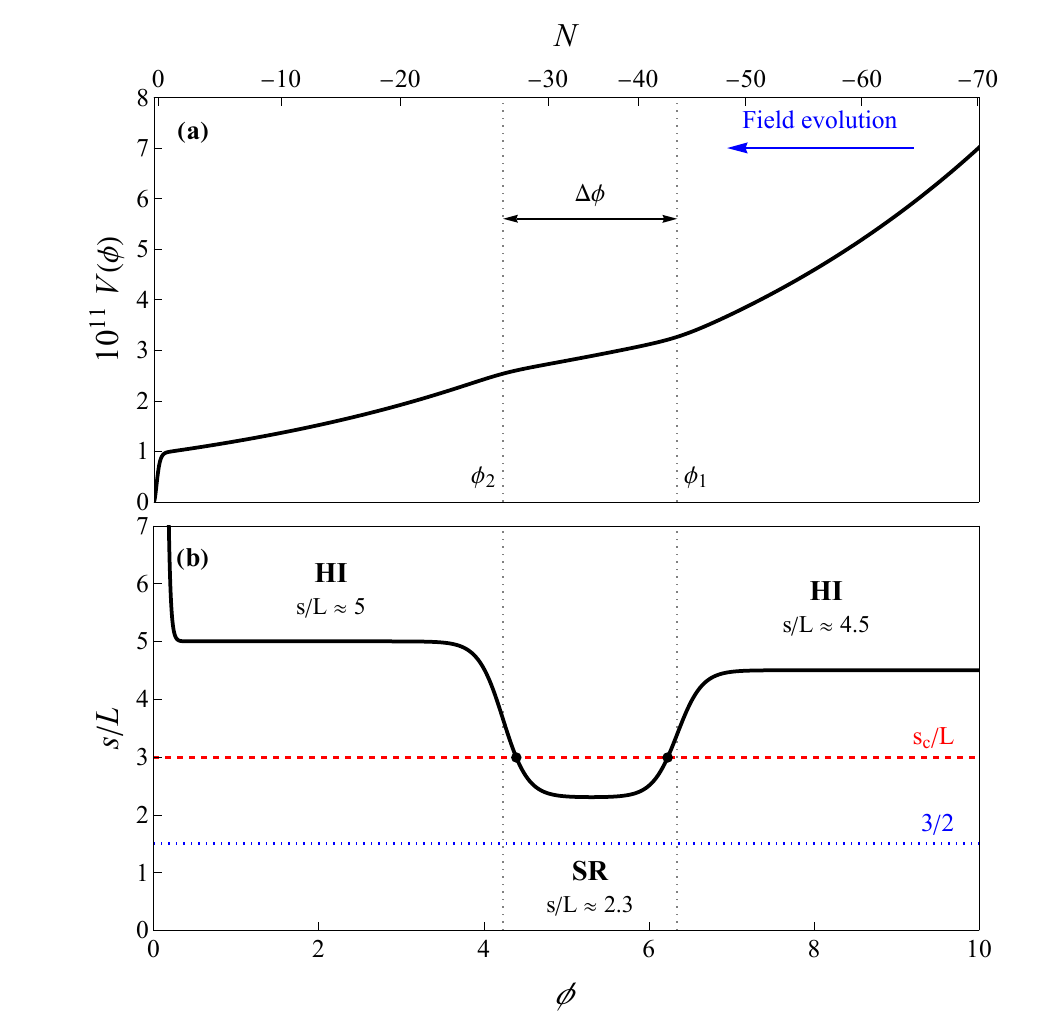}
    \caption{
    The inflationary potential and its logarithmic slope
    for the benchmark parameters of Table~\ref{tab:newmodel}.
    \textit{(a)} The potential $V(\phi)$ of
    Eq.~\eqref{eq:pbh-potential} in reduced Planck units.
    The vertical dotted lines mark the centres of the two
    steps in the logarithmic slope, $\phi_1$ and $\phi_2$,
    separated by $\Delta\phi=\phi_1-\phi_2$.
    The blue arrow indicates the direction of field evolution.
    \textit{(b)} The normalised logarithmic slope
    $x=s/L$, where $s=V_{,\phi}/V$.
    The red dashed line denotes the critical value
    $s_c/L$ of Eq.~\eqref{eq:sc}, and the blue dotted
    line marks $s/L=3/2$, discussed in
    Sec.~\ref{sec:deltaN_transition}.
    The black dots indicate the two crossings of the
    critical slope, at which the HI and SR branches
    exchange stability. The labels HI and SR identify
    the locally stable branch in each region.
    The upper horizontal axis gives the corresponding
    e-fold number $N$ along the numerical background
    trajectory, with $N=0$ at the end of inflation.
    }
    \label{fig:potential_slope}
\end{figure}

We therefore consider a model in which the trajectory
starts on the HI attractor, passes through an intermediate
SR phase and eventually returns to the HI attractor.
The initial HI phase allows for a red-tilted spectrum
on CMB scales, while the duration of the intermediate
SR phase controls the suppression of the angular
velocity and, consequently, the magnitude of the
small-scale enhancement. To realise this sequence,
we consider the potential
\begin{equation}
    V(\phi)=V_0\,\tanh^2\!\left(\frac{\phi}{\mu}\right)
    e^{\lambda\phi}
    \left[1+e^{2(\phi-\phi_1)/d}\right]^{p_1}
    \left[1+e^{2(\phi-\phi_2)/d}\right]^{p_2}.
    \label{eq:pbh-potential}
\end{equation}
The potential is shown in Fig.~\ref{fig:potential_slope}(a)
for the benchmark parameters listed in
Table~\ref{tab:newmodel}. It is smooth and monotonic
throughout the inflationary trajectory, with a mildly
shallow region between $\phi_1$ and $\phi_2$.
Despite the modest variation in the shape of the
potential, the corresponding change in its logarithmic
slope is sufficient to induce two successive exchanges
of stability between the HI and SR branches.

To see this explicitly, the logarithmic slope of
the potential is
\begin{equation}
    s(\phi)\equiv\frac{V_{,\phi}}{V}
    =\frac{4}{\mu\sinh(2\phi/\mu)}+\lambda
    +\sum_{j=1}^{2}\frac{p_j}{d}
    \left[1+\tanh\!\left(
    \frac{\phi-\phi_j}{d}\right)\right].
    \label{eq:pbh-slope}
\end{equation}
As illustrated in Fig.~\ref{fig:potential_slope}(b),
the normalised logarithmic slope $x=s/L$ exhibits
three approximately constant plateaus separated by
two smooth steps. As the inflaton rolls towards
smaller $\phi$, it first traverses a plateau with
$x\simeq4.5$, where the HI branch is stable.
The CMB modes exit the horizon during this phase,
yielding a nearly scale-invariant, red-tilted spectrum
with $n_s\simeq0.97$.

Near $\phi_1$, the logarithmic slope decreases below
the critical value $s_c$, and the trajectory approaches
the SR attractor. On the intermediate plateau,
$x\simeq2.3$, the angular velocity decays exponentially,
providing the conditions for the enhancement of
curvature perturbations discussed in
Sec.~\ref{sec:deltaN_transition}.
Near $\phi_2$, the logarithmic slope increases above
$s_c$ again and approaches $x\simeq5$.
The HI branch consequently recovers its stability.
However, owing to the accumulated suppression of the
angular velocity during the SR phase, the return of
the trajectory to the HI attractor is delayed.
The subsequent recovery of the angular velocity
suppresses the enhancement for modes exiting later,
giving rise to a localised peak in the curvature
power spectrum.

The parameters $\phi_1$ and $\phi_2$ determine the
centres of the two steps in the logarithmic slope,
while their separation
$\Delta\phi\equiv\phi_1-\phi_2$ controls, to a good
approximation, the duration of the intermediate SR
phase and hence the magnitude of the enhancement.
The parameter $d$ determines the width of each step
in field space. For $p_1>0$ and $p_2<0$, the slope
decreases at the first step and increases at the
second, with respective magnitudes $2|p_j|/d$.
Away from the steps and for $\phi\gg\mu$, the
three successive plateau values of $s$ are
$\lambda+2(p_1+p_2)/d$,
$\lambda+2p_2/d$ and $\lambda$.

The factor $\tanh^2(\phi/\mu)$ remains exponentially
close to unity throughout these three stages.
It becomes important only near the origin, where
it produces a rapid increase in the logarithmic
slope and brings inflation to an end.
The parameter $\mu$ sets the field scale at which
this steepening occurs. Finally, $V_0$ fixes the
overall normalisation of the curvature power spectrum
without affecting the logarithmic slope or the
background trajectory in e-fold time.

\begin{table}[tbp]
\centering\small\setlength{\tabcolsep}{4pt}
\begin{tabular}{llll}
\hline
$L=0.0471$ & $\mu=0.05$ & $\lambda=0.2355\;(=5L)$ & $d=0.3$\\
$p_1=0.015543$ & $p_2=-0.0190755$ & $\phi_1=6.345550$ & $\phi_2=4.234801$\\
$V_0=9.47626\times10^{-12}$ & $\phi_i=9.985639$ & $\theta_i=\pi/3$ & $\phi'_i=-0.140598$\\
$w_i=0.100160$ & $\kappa\simeq0.71239$ & $N_i=-70$ & $H_i=4.83709\times10^{-6}$\\
\hline
\end{tabular}
\caption{Parameters and initial conditions of the model~\eqref{eq:pbh-potential} ($\Mp=1$). The
subscript $i$ denotes the start of the background integration, and $N=0$ at the end of inflation
($\epsilon=1$). $w_i$ is the initial angular velocity $w=f\theta'$ (Sec.~\ref{sec:efold}),
$\kappa=w_i/|\phi'_i|$ the initial seed, and $H_i$ the initial Hubble rate from the Friedmann
equation.}
\label{tab:newmodel}
\end{table}

\begin{figure}[tbp]
    \centering
    \safeincludegraphics[width=\textwidth]
    {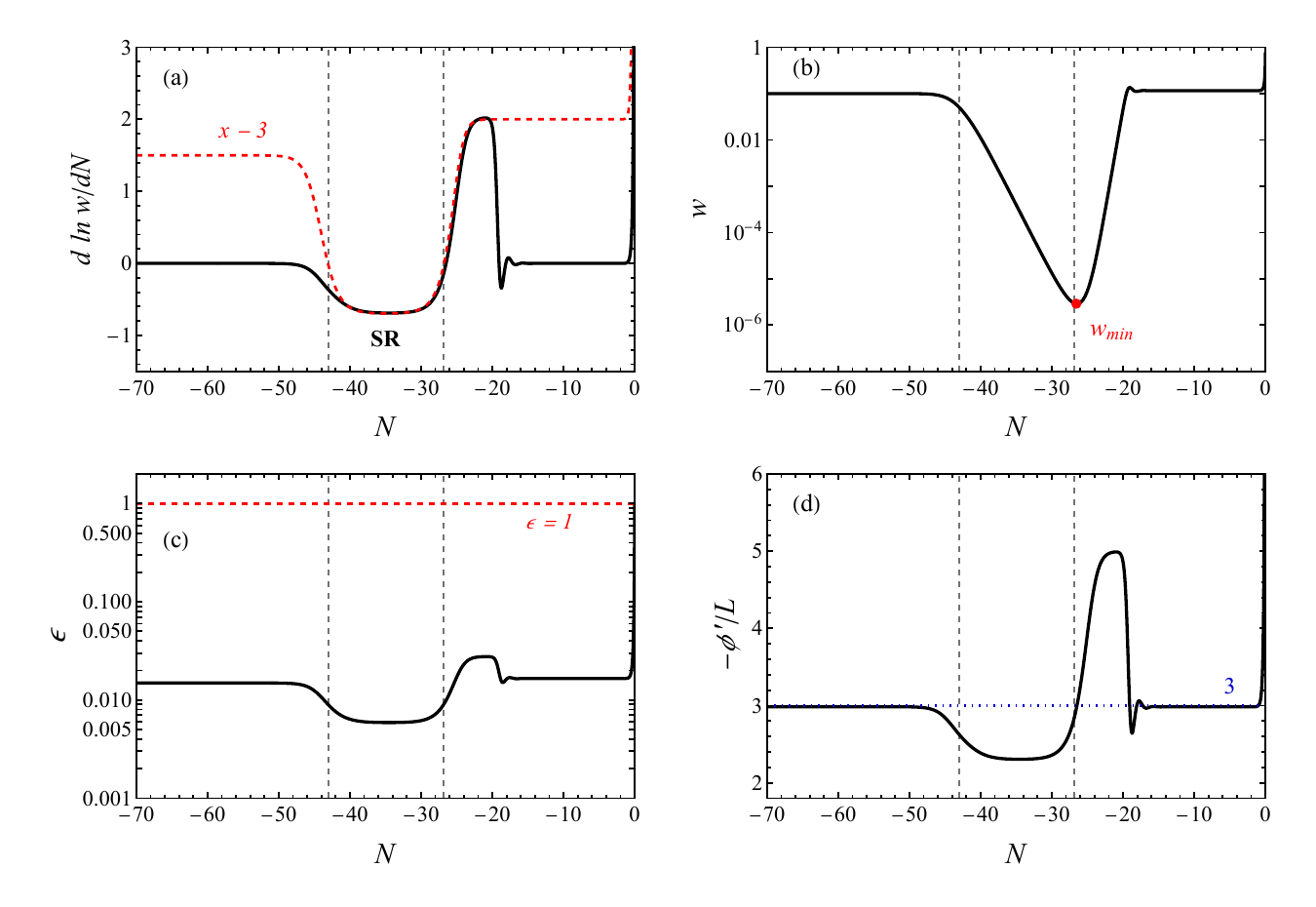}
    \caption{Background evolution for the potential~\eqref{eq:pbh-potential} with the parameters
    and initial conditions of Table~\ref{tab:newmodel}.
    \emph{(a)} $d\ln w/dN$ (solid black) and its SR approximation $x-3$ (dashed red).
    \emph{(b)} Angular velocity $w$ (logarithmic scale); the red point marks its minimum,
    $w_{\min}\simeq2.9\times10^{-6}$.
    \emph{(c)} $\epsilon$ (logarithmic scale); the red dashed line is the end of inflation,
    $\epsilon=1$.
    \emph{(d)} Normalised radial velocity $-\phi'/L$, with its HI value $-\phi'/L\simeq3$ (blue
    dotted).
    The vertical grey dashed lines mark the two crossings of $s=s_c$. The vertical ranges of
    panels (a) and (d) are restricted to show the two transitions.}
    \label{fig:newbg}
\end{figure}

Figure~\ref{fig:newbg} shows the background for the parameters and initial conditions of
Table~\ref{tab:newmodel}. The trajectory starts on the HI attractor, with $\epsilon\simeq0.015$,
$w\simeq0.10$ and $\phi'\simeq-3L$. At $N\simeq-43.05$ the slope falls below $s_c$ and the trajectory
approaches the SR attractor, where $\epsilon\simeq s^2/2\simeq6\times10^{-3}$ and
$\phi'\simeq-s\simeq-2.3L$. This should be contrasted with the ultra-slow-roll scenario, in which the slow-roll parameter $\epsilon$ must decrease by at least seven orders of magnitude relative to its value at the CMB pivot scale to achieve the enhancement of the primordial curvature power spectrum required for primordial black hole formation \cite{GarciaBellido:2017mdw, Germani:2017bcs, Motohashi:2017kbs}.

The evolution of the angular velocity during this phase controls the enhancement. From the
background equations,
\begin{equation}
    \frac{d\ln w}{dN}
    =-(3-\epsilon)
    -\frac{\phi'}{L}\coth\!\left(\frac{\phi}{L}\right)
    \simeq x-3,
    \label{eq:pbh-w-evolution}
\end{equation}
where the last step holds on the SR attractor for $\phi\gg L$ and $\epsilon\ll1$. As shown in
Fig.~\ref{fig:newbg}(a), this approximation follows the numerical solution throughout the
intermediate plateau, where $d\ln w/dN\simeq-0.7$. The angular velocity therefore decreases by more
than four orders of magnitude, to a minimum $w_{\min}\simeq2.9\times10^{-6}$ at $N\simeq-26.49$,
shortly after the second crossing of the critical slope at $N\simeq-26.79$. The two times differ
because of Eq.~\eqref{eq:dN_b}: the crossing is fixed by the stability of the instantaneous SR
solution, whereas $w$ is minimal when the actual radial velocity satisfies $b=3-\epsilon$, and $b$
lags behind $x$.

After the second bifurcation, the angular velocity grows, and the trajectory is recaptured by the HI
attractor, with $\epsilon\simeq0.017$, $w\simeq0.12$ and $\phi'\simeq-3L$. It stays there until the
steepening of the potential near the origin ends inflation, about $70$ e-folds after the start.

\paragraph{Spectrum.}
We integrate the coupled Mukhanov--Sasaki system~\eqref{eq:MS} for $279$ modes that exit the horizon
in $-64\leq N_k\leq-14$, with Bunch--Davies initial conditions at $Z_{\rm BD}=200$, and evaluate the
spectra at $N=-5$, when the trajectory is back on the HI attractor. For the modes exiting at
$N_k=-60$ and $-25$, moving the evaluation time between $N=-8$ and $-3$ changes the curvature
spectrum by less than $10^{-6}$ in relative terms. The isocurvature spectrum at $N=-5$ is negligible,
$\mathcal P_{\mathcal S}/\mathcal P_{\mathcal R}<4\times10^{-15}$ over the sampled range.

\begin{figure}[tbp]
    \centering
    \safeincludegraphics[width=0.92\textwidth]{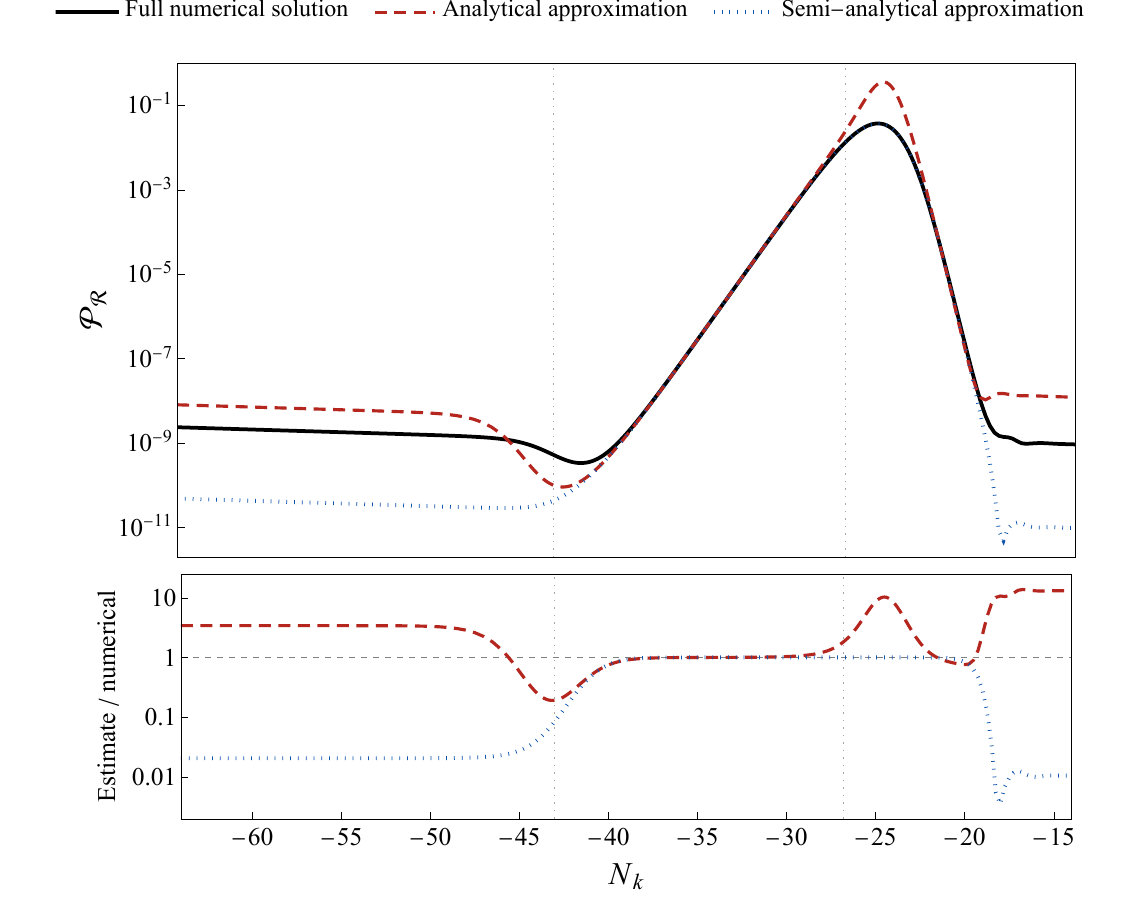}
    \caption{Curvature power spectrum as a function of the horizon-exit time $N_k$ for the
    potential~\eqref{eq:pbh-potential} with the parameters of Table~\ref{tab:newmodel}.
    \emph{Upper panel:} numerical solution of the coupled Mukhanov--Sasaki equations (solid black),
    closed-form estimate~\eqref{eq:Pzeta_closed} in the constant-slope approximation (dashed red),
    and semi-analytical solution of Eq.~\eqref{eq:dN_transfer} along the time-dependent background
    (dotted blue).
    \emph{Lower panel:} ratios of the two estimates to the numerical spectrum, with the same line
    styles; the horizontal dashed line marks unity. The vertical dotted lines mark the two crossings
    of $s=s_c$. Both estimates are shown over the full range of modes to illustrate their domains of
    validity.}
    \label{fig:newspec}
\end{figure}

As Fig.~\ref{fig:newspec} shows, the spectrum decreases slowly with $N_k$ during the first HI phase.
We associate $N_*=-60$ with the pivot scale $k_*=0.05\,\mathrm{Mpc}^{-1}$, so that
$k/k_*=\ee^{N_k-N_*}H_k/H_*$. At the pivot,
\begin{equation}
    A_s\simeq2.10\times10^{-9},\qquad
    n_s\simeq0.9697,\qquad
    r\simeq\frac{2H_*^2}{\pi^2 A_s}\simeq1.68\times10^{-3},
    \label{eq:pbh_cmb}
\end{equation}
where $n_s$ is obtained from a local fit about the pivot with $\dd\ln k=(1-\epsilon_k)\dd N_k$, and
$r$ uses the leading-order tensor spectrum. The tilt is consistent with the Planck value
$n_s=0.9649\pm0.0042$ \cite{Planck2018X}.

Modes that exit during the first transition form a dip, with
$\mathcal P_{\mathcal R}\simeq3.36\times10^{-10}$ at $N_k\simeq-41.5$; the spectrum then grows by
about eight orders of magnitude. Over $-37\leq N_k\leq-30$ we find
$\mathcal P_{\mathcal R}\propto k^{1.37}$, in agreement with the slope expected for $x\simeq2.3$:
$2(3-x)=1.4$, or $1.38$ once the $\mathcal O(\epsilon)$ variations of $H$ and $w$ are included. The
largest value on our grid is
\begin{equation}
    \mathcal P_{\max}\simeq3.70\times10^{-2},\qquad
    N_{k,\mathrm{peak}}\simeq-25.0,\qquad
    k_{\mathrm{peak}}\simeq5.49\times10^{13}\,\mathrm{Mpc}^{-1},
    \label{eq:pbh_peak}
\end{equation}
a factor $1.76\times10^7$ above the pivot amplitude. The full width at half maximum is
$\Delta N_k\simeq2.64$, i.e.\ $\Delta\ln k\simeq2.59$. The peak mode exits about $1.5$ e-folds after
$w$ reaches its minimum. As $w$ recovers, the spectrum falls steeply, approximately as $k^{-3.66}$
over $-23\leq N_k\leq-20$, and returns to a level of order $10^{-9}$ during the final HI phase.

\paragraph{Comparison with the $\delta N$ estimates.}
We now compare the numerical spectrum with the two estimates of Sec.~\ref{sec:deltaN_transition}:
the closed form~\eqref{eq:Pzeta_closed}, which assumes a constant slope during horizon crossing, and
the solution of Eq.~\eqref{eq:dN_transfer} along the actual background, computed with the piecewise
solution~\eqref{eq:dN_piecewise}. For the latter we evaluate $b=3-\epsilon+\dd\ln w/\dd N$ along the
numerical background, start each mode at $Z=200$, use intervals $\Delta N=0.025$, and evaluate
Eq.~\eqref{eq:dN_final} four e-folds after horizon exit.

Both estimates reproduce the growth of the spectrum for modes exiting on the SR plateau
(Fig.~\ref{fig:newspec}). At $N_k=-34$, where $x_k\simeq2.3$, the closed form agrees with the
numerical result to within $0.1\%$, which confirms that the spectrum scales as the inverse square of
the angular velocity at horizon exit; this is what drives the rapid enhancement.

Closer to the second bifurcation the closed form becomes less accurate: the discrepancy is about
$3.4\%$ at $N_k=-30$ and $21\%$ at $N_k=-28$. For the peak mode, $N_k=-25$, it gives
$\mathcal P_\zeta\simeq0.317$, a factor of about $8.6$ above the numerical result. This is not
because $w$ has grown: at this time $w_k/L\simeq1.2\times10^{-4}$ is still very small. Rather, the
slope changes appreciably during horizon crossing, with $x_k\simeq4.17$ and $x'_k\simeq0.71$, while
the radial velocity has not yet adjusted to the instantaneous SR value, $b_k\simeq3.93$.

Keeping the time dependence of the background largely removes the discrepancy. The semi-analytical
estimate agrees with the numerical spectrum to better than $1\%$ over $-37\leq N_k\leq-22$, which
covers the growing branch, the peak and much of the falling branch (lower panel of
Fig.~\ref{fig:newspec}). Its accuracy on the falling branch is an empirical finding for this
trajectory: after the second crossing the background needs a finite time to return to HI, and $w$
can grow appreciably between horizon exit and the evaluation of $D_k$.

\begin{figure}[tbp]
    \centering
    \safeincludegraphics[width=0.85\textwidth]{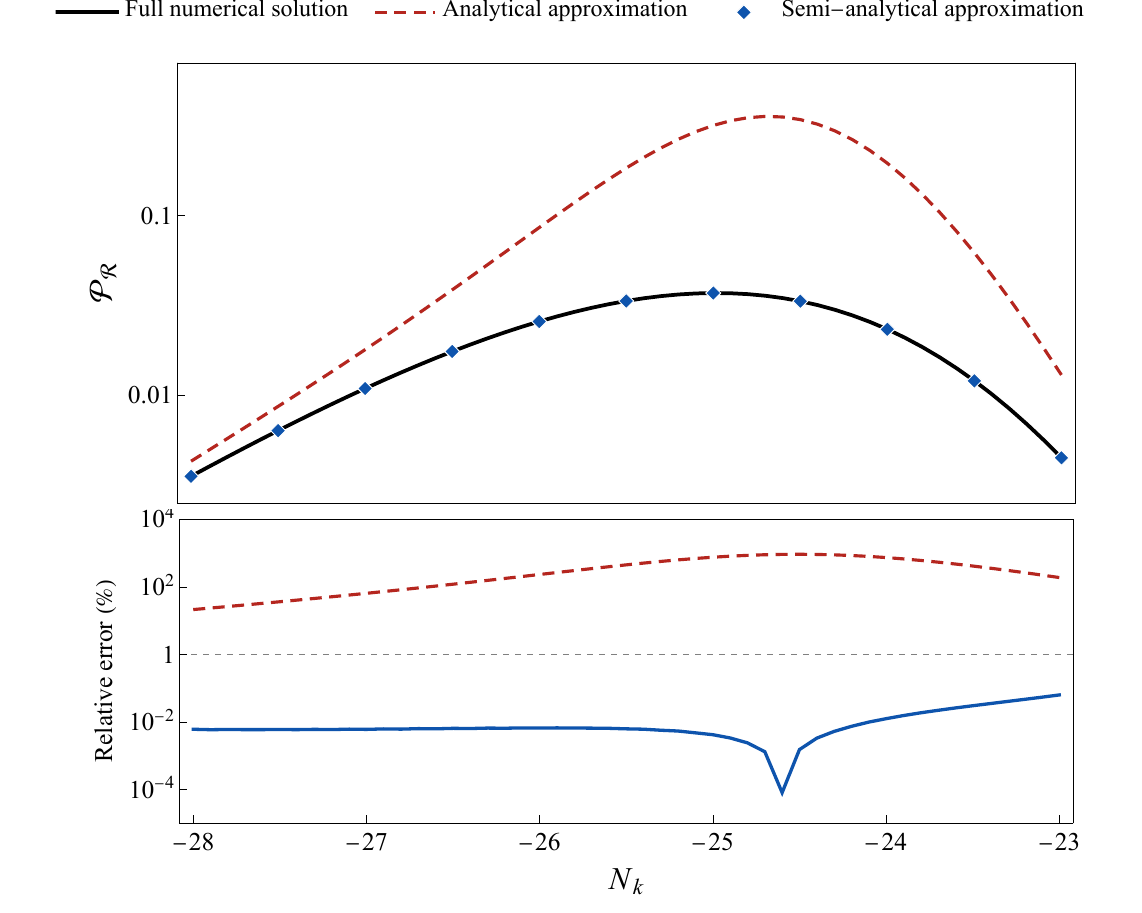}
    \caption{Comparison of the curvature power spectrum
    near its maximum.
    \emph{Upper panel:} full numerical solution of the
    coupled two-field perturbation equations
    (solid black line), analytical approximation
    \eqref{eq:Pzeta_closed} (dashed red line), and
    semi-analytical approximation obtained by solving
    Eq.~\eqref{eq:dN_transfer} along the evolving
    background (blue diamonds).
    \emph{Lower panel:} absolute relative errors of
    the analytical (dashed red) and semi-analytical
    (solid blue) approximations with respect to the
    full numerical solution, calculated as
    $100\,|\mathcal{P}_{\mathcal R}^{\rm approx}
    /\mathcal{P}_{\mathcal R}^{\rm num}-1|$.
    The semi-analytical approximation agrees with
    the full numerical solution to better than
    $0.064\%$ throughout the displayed interval.}
    \label{fig:pbh_transfer}
\end{figure}

Figure~\ref{fig:pbh_transfer} shows the peak region in more detail. For $N_k=-25$ the
semi-analytical calculation gives $\mathcal P_\zeta\simeq0.036992$, against the numerical
$\mathcal P_{\mathcal R}\simeq0.036991$, and the relative difference stays below $0.07\%$ for all
$51$ modes sampled in $-28\leq N_k\leq-23$. For the peak mode, moving the evaluation from three to
five e-folds after horizon exit changes the result by less than $0.05\%$.

To isolate the role of the delayed radial response, we repeat the calculation for the peak mode with
$b$ replaced by $x(N)$ in Eq.~\eqref{eq:dN_transfer} and its initial conditions, keeping the same
$H(N)$ and $w(N)$. Since $w'/w=b-3+\epsilon$, this is a sensitivity test at fixed background, not a
second consistent background. It gives $\mathcal P_\zeta\simeq0.0247$, about $33\%$ below the
numerical result. Even with the time dependence of the slope included, the lag of the radial
velocity behind its instantaneous SR value thus has an appreciable effect on the peak height.

Both estimates deteriorate for modes that exit around the first bifurcation and during the two HI
phases (Fig.~\ref{fig:newspec}). At the dip, $N_k\simeq-41.5$, the closed form and the
semi-analytical estimate give about $38\%$ and $33\%$ of the numerical power, respectively. On the
initial and final HI plateaus the semi-analytical estimate is too small by factors of about $49$ and
$100$, at $N_k=-60$ and $-16$. There $w/L\simeq2$--$2.5$, so the spectator approximation common to
both estimates fails: the coupling between radial and angular perturbations and the radial terms of
Eq.~\eqref{eq:Qcons} must be retained. Allowing for the time dependence of the background is thus
what matters near the peak, where $w$ is still small at horizon exit.

\paragraph{Comparison with flat field space.}

To assess the role of field-space curvature in the
amplification mechanism, we repeat our calculation
for a flat field-space metric,
$\dd l^2=\dd\phi^2+\phi^2\dd\theta^2$, keeping the
functional form and all shape parameters of the
potential~\eqref{eq:pbh-potential} unchanged.
We also retain the initial values of $\phi'$ and $w$
given in Table~\ref{tab:newmodel}, while adjusting
$\phi_i=13.54013$ and $V_0=1.11846\times10^{-9}$
to reproduce both the total duration of inflation
of $70$ e-folds and the curvature power spectrum
amplitude $\mathcal P_{\mathcal R,*}\simeq
2.10\times10^{-9}$ at $N_*=-60$.
The latter adjustment leaves the background evolution
in e-fold time unchanged, since the logarithmic slope
$s=V_{,\phi}/V$ is independent of $V_0$.

\begin{figure}[t]
    \centering
    \safeincludegraphics[width=\textwidth]
    {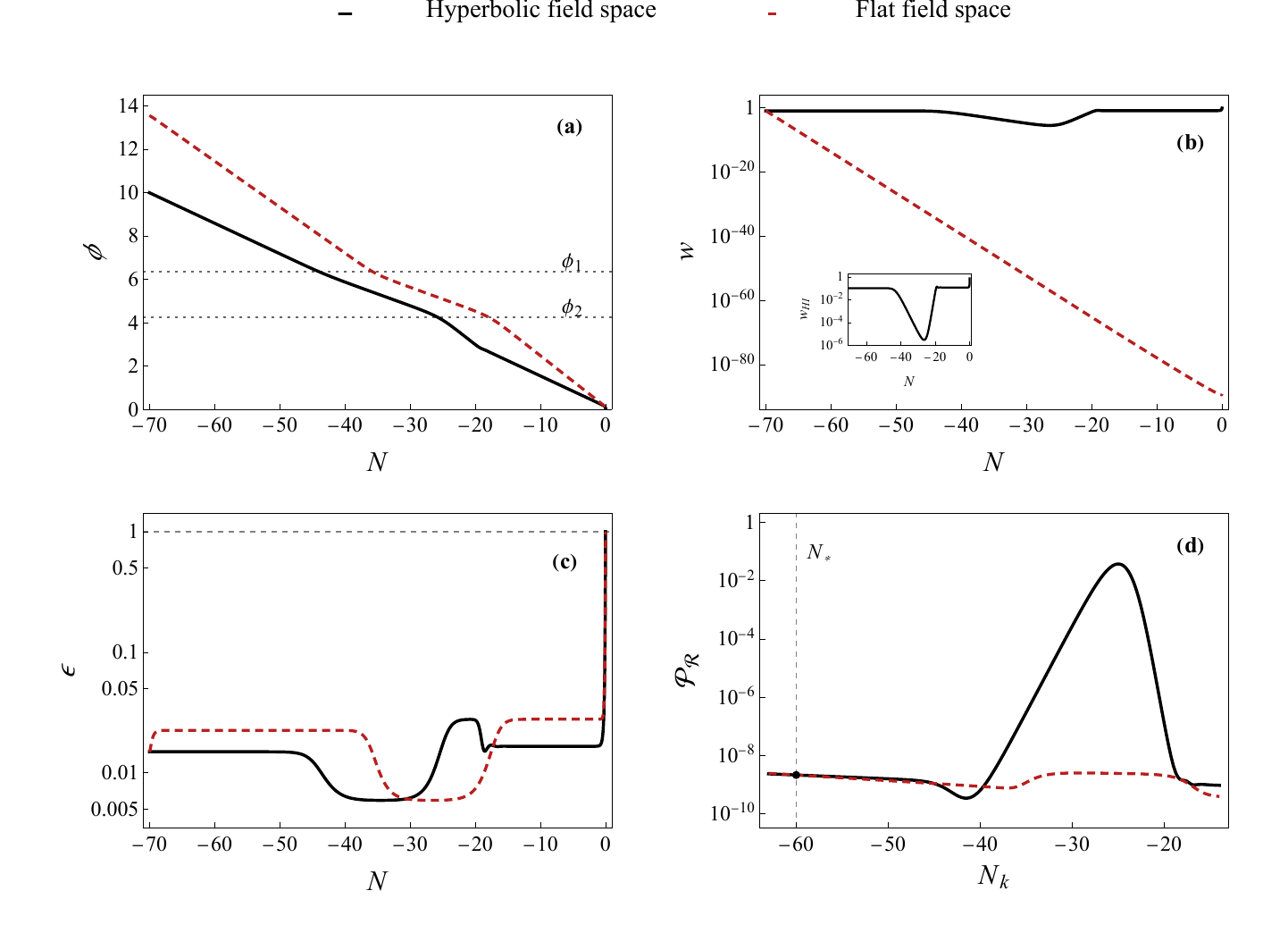}
    \caption{\
    Comparison between hyperbolic (solid black)
    and flat (dashed red) field spaces for the same
    potential shape, with the total duration of
    inflation and the scalar amplitude at the CMB
    pivot matched in both models.
    \textit{(a)} Evolution of the radial field
    $\phi$. The horizontal dotted lines indicate
    the centres $\phi_1$ and $\phi_2$ of the two
    steps in the logarithmic slope.
    \textit{(b)} Evolution of the angular velocity
    $w=f\theta'$. The inset shows the hyperbolic
    solution over a narrower vertical range.
    \textit{(c)} Evolution of the first slow-roll
    parameter $\epsilon$, with the horizontal
    dashed line marking the end-of-inflation
    condition $\epsilon=1$.
    \textit{(d)} Final curvature power spectra
    as functions of the horizon-exit e-fold
    $N_k$. The vertical dashed line marks the
    pivot $N_*=-60$, at which the two spectra
    are normalised to the same amplitude.
    }
    \label{fig:flat_comparison}
\end{figure}

The difference between the two geometries can be
understood directly from Eq.~\eqref{eq:wp}. In flat
field space, $f(\phi)=\phi$, and hence
\begin{equation}
    \frac{\dd\ln w}{\dd N}
    =-(3-\epsilon)-\frac{\phi'}{\phi}
    \simeq -3,
\end{equation}
where the last approximation holds for
$\epsilon\ll1$ and $|\phi'|/\phi\ll1$.
The angular velocity therefore decays rapidly and
the trajectory becomes effectively radial.
In hyperbolic field space, by contrast,
$f_{,\phi}/f\simeq1/L$ at large radius, allowing
the radial motion to compensate for the Hubble
damping of the angular velocity. This enables
the successive transitions between the HI and SR
branches discussed above.

Figure~\ref{fig:flat_comparison} compares the two
background evolutions and their curvature power
spectra. Although both models exhibit a reduction
in $\epsilon$ as the field traverses the shallower
region of the potential, the flat model produces
only a modest enhancement, reaching
$\mathcal P_{\mathcal R}\simeq2.47\times10^{-9}$
at $N_k\simeq-29.2$, corresponding to a factor
of approximately $1.18$ relative to the pivot
amplitude. The hyperbolic model instead reaches
$\mathcal P_{\mathcal R}\simeq3.70\times10^{-2}$
at $N_k\simeq-25$, corresponding to an enhancement
of approximately $1.76\times10^7$.
Thus, for the potential considered here, the
shallow region alone is insufficient to generate
the large enhancement. The latter relies on the
angular dynamics supported by the negatively
curved field space and the delayed return to the
HI attractor.

\section{Primordial black hole production}
\label{sec:pbh}

The enhanced curvature perturbations of Fig.~\ref{fig:newspec} produce large density fluctuations
when the corresponding modes re-enter the Hubble radius. Where the overdensity is large enough,
gravitational collapse overcomes the radiation pressure and forms primordial black holes
(PBHs)~\cite{SasakiSuyamaTanakaYokoyama2018}. In this section we estimate the characteristic mass
and the abundance of the PBHs associated with the peak obtained in Sec.~\ref{sec:transition_spectrum}.

\subsection{Horizon re-entry and the PBH mass scale}
\label{sec:pbh_mass_scale}

The maximum of the numerical curvature spectrum occurs for the mode that exits at
$N_{\rm peak}\simeq-25$. To relate this exit time to a physical scale we use the horizon-crossing
condition $k=aH$ for both the mode of interest and the CMB pivot scale
$k_*=0.05\,\mathrm{Mpc}^{-1}$. With $N=\ln(a/a_{\rm end})$,
\begin{equation}
 k(N_k)=k_*\,\ee^{N_k-N_*}\,\frac{H(N_k)}{H(N_*)}.
 \label{eq:pbh_exit_scale}
\end{equation}
The Hubble rate changes appreciably between the two exit times. For $N_*=-60$, as in the
normalisation of Sec.~\ref{sec:transition_spectrum}, $H(N_{\rm peak})/H(N_*)\simeq0.692$, so that
\begin{equation}
 k_{\rm peak}\simeq5.49\times10^{13}\,\mathrm{Mpc}^{-1}.
 \label{eq:pbh_kpeak}
\end{equation}

We assume that the modes around the peak re-enter the Hubble radius during radiation domination.
Denoting quantities at re-entry by the subscript $f$, the mass inside a Hubble volume is
\begin{equation}
 M_H(k)=\frac{4\pi}{3}\rho_f H_f^{-3}=\frac{4\pi\Mp^2}{H_f},
 \qquad k=a_fH_f,
 \label{eq:pbh_horizon_mass}
\end{equation}
where we used $\rho_f=3\Mp^2H_f^2$. In radiation domination
\begin{equation}
 \rho_f=\frac{\pi^2}{30}g_{*,f}T_f^4,
\end{equation}
with $g_{*,f}$ the effective number of relativistic degrees of freedom in the energy density.
Taking $a_0=1$ and assuming conservation of comoving entropy after reheating,
\begin{equation}
 H_f=\left(\frac{\pi^2g_{*,f}}{90}\right)^{1/2}\frac{T_f^2}{\Mp},
 \qquad
 a_f=\left(\frac{g_{*s,0}}{g_{*s,f}}\right)^{1/3}\frac{T_0}{T_f},
 \label{eq:pbh_radiation}
\end{equation}
where $g_{*s}$ counts the degrees of freedom in the entropy density and the subscript $0$ refers
to the present epoch. We assume that a fixed fraction $\gamma$ of the horizon mass collapses,
\begin{equation}
 M_{\rm PBH}(k)=\gamma M_H(k),
 \label{eq:pbh_collapse_mass}
\end{equation}
with the fiducial value $\gamma=0.2$~\cite{SasakiSuyamaTanakaYokoyama2018,CarrKohriSendoudaYokoyama2010}.
Combining Eqs.~\eqref{eq:pbh_horizon_mass}--\eqref{eq:pbh_collapse_mass}, eliminating $T_f$ and
setting $g_{*,f}=g_{*s,f}$, we obtain
\begin{equation}
 M_{\rm PBH}(k)\simeq5.55\times10^{19}\,\mathrm{g}
 \left(\frac{\gamma}{0.2}\right)
 \left(\frac{g_{*,f}}{106.75}\right)^{-1/6}
 \left(\frac{k}{10^{13}\,\mathrm{Mpc}^{-1}}\right)^{-2},
 \label{eq:Mk}
\end{equation}
for $T_0=2.7255\,\mathrm{K}$ and $g_{*s,0}=3.91$. For the peak wavenumber~\eqref{eq:pbh_kpeak}
and $g_{*,f}=g_{*s,f}=106.75$, the mode re-enters at $T_f\simeq3.20\times10^6\,\mathrm{GeV}$, and
\begin{equation}
 M_{\rm PBH}(k_{\rm peak})\simeq1.85\times10^{18}\,\mathrm{g}\simeq9.28\times10^{-16}M_\odot.
 \label{eq:pbh_peak_mass}
\end{equation}
This sets the characteristic mass scale. Since the enhancement extends over a finite range of
wavenumbers, the PBHs have an extended mass distribution whose maximum need not coincide with
$M_{\rm PBH}(k_{\rm peak})$.

\subsection{PBH formation probability and initial mass fraction}
\label{sec:pbh_abundance}

We now estimate the fraction of the energy density that collapses into PBHs at formation,
keeping $N_*=-60$ and assuming that the perturbations are adiabatic at the onset of radiation
domination. In linear perturbation theory, the power spectrum of the
comoving density contrast during radiation domination can
be expressed in terms of the primordial curvature power
spectrum. Let $k$ denote the comoving wavenumber associated
with the PBH formation scale, corresponding to a comoving
smoothing radius $R=1/k$, and let $q$ label the individual
Fourier modes contributing to the density contrast on
this scale. At the horizon re-entry time $t_f(k)$,
defined by $k=a_fH_f$, the density power spectrum is
given by~\cite{AndoInomataKawasaki2018}
\begin{equation}
    \mathcal{P}_{\delta}(q,t_f(k))
    =\frac{16}{81}
    \left(\frac{q}{k}\right)^4
    \left[T\left(q/k\right)\right]^2
    \mathcal{P}_{\mathcal R}(q),
    \label{eq:pbh_density_power}
\end{equation}
where $\mathcal{P}_{\mathcal R}(q)$ is the final curvature
power spectrum obtained in
Sec.~\ref{sec:transition_spectrum}. The factor
$(q/k)^4$ originates from the linear relation between
the comoving density contrast and the gravitational
potential, whereas the radiation transfer function $T$,
evaluated at $q/k=q/(a_fH_f)$, accounts for the evolution
of the perturbations during radiation domination and is
given by
\begin{equation}
    T\left(q/k\right)
    =3\,\frac{\sin(q/\sqrt{3}k) - (q/\sqrt{3}k)\cos(q/\sqrt{3}k)}{(q/\sqrt{3}k)^3}.
    \label{eq:pbh_rad_transfer}
\end{equation}
Thus, for a given formation scale $k$, all Fourier modes
$q$ contributing to the density contrast smoothed over
the comoving radius $R=1/k$ are evaluated at the same
time $t_f(k)$.

\begin{figure}[tbp]
\centering
\includegraphics[width=\linewidth]{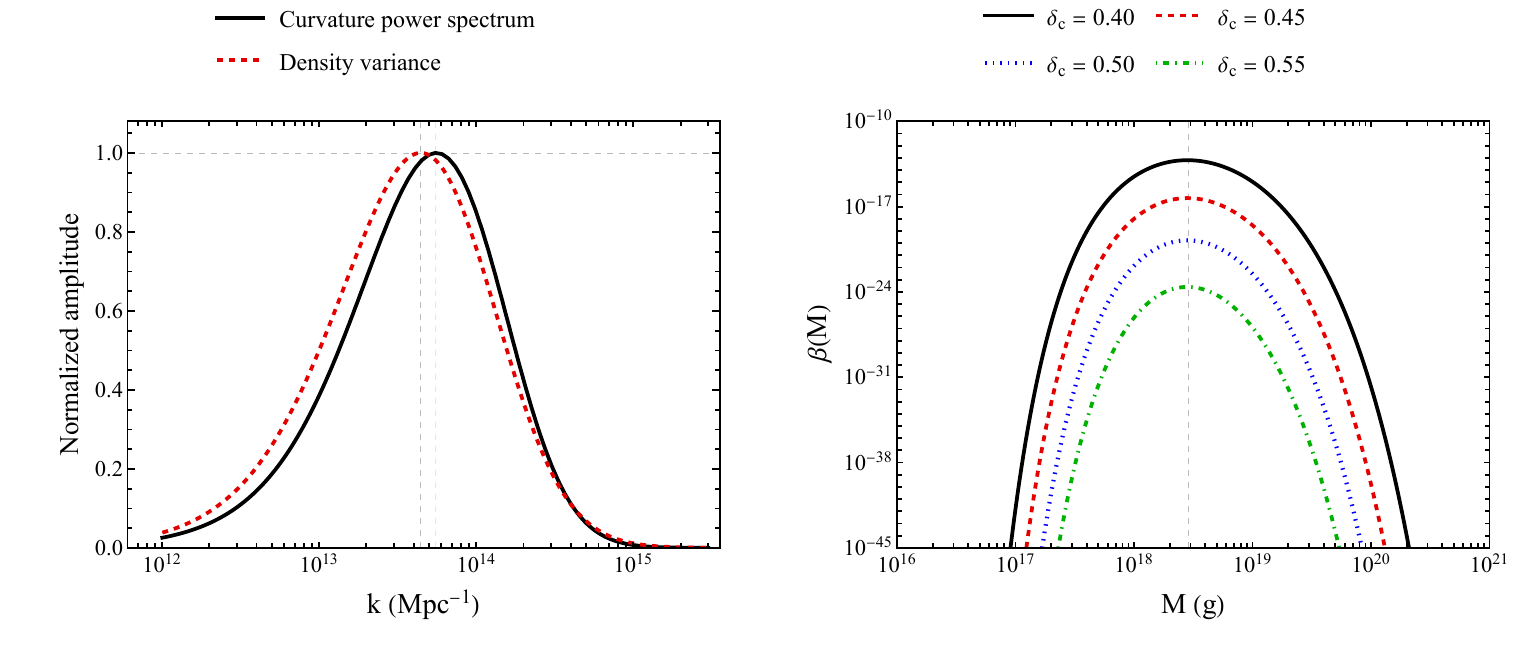}
\caption{\emph{Left:} curvature power spectrum (solid black) and smoothed density variance
(dashed red), each normalised to its maximum; the dotted vertical lines mark the two peak
wavenumbers. \emph{Right:} estimated initial PBH energy fraction for four illustrative collapse
thresholds, assuming Gaussian statistics and $\gamma=0.2$. The vertical line marks the common
maximum at $M\simeq2.87\times10^{18}\,\mathrm{g}$.}
\label{fig:pbh_formation}
\end{figure}

We adopt a Gaussian window function in Fourier space,
$W(q/k)=\exp[-q^2/(2k^2)]$, to smooth the density
contrast over the comoving scale $R=1/k$. The resulting
variance is given by~\cite{YoungByrnesSasaki2014, AndoInomataKawasaki2018}.

\begin{equation}
 \sigma^2(k)=\int_0^\infty\frac{\dd q}{q}\,W^2(q/k)\,\mathcal P_\delta(q,t_f(k))
 =\frac{16}{81}\int_0^\infty\frac{\dd q}{q}\left(\frac{q}{k}\right)^4 W^2(q/k)\,T^2(q/k)\,
 \mathcal P_{\mathcal R}(q).
 \label{eq:pbh_sigma}
\end{equation}
We use Eq.~\eqref{eq:Mk} to associate each smoothing scale with a mass and write
$\sigma(M)=\sigma[k(M)]$. For our spectrum $\sigma(k_{\rm peak})\simeq0.0544$, and the maximum on
our grid is $\sigma_{\rm max}\simeq0.0549$ at $k_\sigma\simeq4.40\times10^{13}\,\mathrm{Mpc}^{-1}$,
i.e.\ $M(k_\sigma)\simeq2.87\times10^{18}\,\mathrm{g}$ for $\gamma=0.2$. The variance peaks at a
smaller wavenumber than the curvature spectrum (Fig.~\ref{fig:pbh_formation}, left), because
Eq.~\eqref{eq:pbh_sigma} weights a finite range of neighbouring modes; since $M\propto k^{-2}$,
the corresponding mass is about $55\%$ larger than $M(k_{\rm peak})$.

For an indicative estimate, we treat the smoothed linear density contrast $\delta_R$ as a Gaussian
variable and impose the threshold $\delta_R>\delta_c$. Including the Press--Schechter factor of two
and the collapse efficiency $\gamma$, the initial energy fraction associated with each scale is
\begin{equation}
 \beta(M)=2\gamma\int_{\delta_c}^{\infty}\frac{\dd\delta_R}{\sqrt{2\pi}\,\sigma(M)}
 \exp\!\left[-\frac{\delta_R^2}{2\sigma^2(M)}\right]
 =\gamma\,\operatorname{erfc}\!\left(\frac{\delta_c}{\sqrt{2}\,\sigma(M)}\right).
 \label{eq:pbh_beta}
\end{equation}
For fixed $\gamma$ and a positive, scale-independent $\delta_c$, $\beta$ increases monotonically
with $\sigma$, so all curves in the right panel of Fig.~\ref{fig:pbh_formation} peak at the same
mass. For $\delta_c=0.45$ collapse probes fluctuations about $8.2$ standard deviations above the
mean at the maximum of the variance, and $\beta_{\rm max}\simeq5.0\times10^{-17}$. For
$\delta_c=0.40$, $0.50$ and $0.55$ we find $\beta_{\rm max}\simeq6.45\times10^{-14}$,
$1.71\times10^{-20}$ and $2.58\times10^{-24}$, respectively.

These values illustrate the extreme sensitivity of
the initial PBH abundance to the collapse threshold.
The numerical value of $\delta_c$ depends on the
perturbation profile, the choice of collapse variable
and the smoothing prescription
\cite{Musco2019,AndoInomataKawasaki2018,
YoungByrnesSasaki2014,Gow2021}.
In particular, thresholds calibrated using a real-space
top-hat window or a collapse criterion based on the
compaction function cannot be directly transferred to
the Gaussian-smoothed linear density contrast employed
in Eq.~\eqref{eq:pbh_sigma}.
We therefore treat $\delta_c$ as a free,
scale-independent effective parameter of our
Press--Schechter estimate. The values
$\delta_c=0.40,\,0.45,\,0.50$ and $0.55$ are chosen
to illustrate the sensitivity of the predicted PBH
abundance to the collapse criterion, with
$\delta_c=0.45$ serving as a benchmark.
A dedicated calibration of the threshold for the
perturbation profiles generated by our model and the
adopted Gaussian window lies beyond the scope of
the present analysis.

\subsection{Present-day abundance}
\label{sec:pbh_present}

PBHs that form at different times are diluted differently relative to the radiation. Keeping
$N_*=-60$, assuming re-entry during radiation domination, neglecting accretion, mergers and
evaporation, and assuming conservation of comoving entropy, the energy density of each PBH
population scales as $a^{-3}$. Its initial energy fraction is then converted into a fraction of the
present dark matter density by the factor
\begin{equation}
 \mathcal G(M)=\frac{\rho_{\rm rad}(T_f)}{\rho_{\rm DM,0}}\left(\frac{a_f}{a_0}\right)^3
 =\frac{\pi^2}{30}\frac{g_{*,f}}{g_{*s,f}}\frac{g_{*s,0}T_0^3}{\rho_{\rm DM,0}}\,T_f(M),
 \label{eq:pbh_growth}
\end{equation}
where $T_f(M)$ is the formation temperature and $\rho_{\rm DM,0}$ the present dark matter density.
For $\Omega_{\rm DM}h^2=0.12$, $g_{*,f}=g_{*s,f}=106.75$ and $\gamma=0.2$, the mass--temperature
relation of Sec.~\ref{sec:pbh_mass_scale} gives
\begin{equation}
 \mathcal G(M)\simeq4.41\times10^{15}\left(\frac{M}{2.87\times10^{18}\,\mathrm{g}}\right)^{-1/2},
 \label{eq:pbh_growth_mass}
\end{equation}
the larger weight at small masses reflecting their earlier formation.

To sum over a finite range of scales, we adopt the measure $\dd\ln R$ of Ref.~\cite{Gow2021} and
assign to each interval the initial energy fraction $\beta[M(R)]\,\dd\ln R$, with $\beta$ from
Eq.~\eqref{eq:pbh_beta}; this neglects the overlap of collapsing regions identified on different
scales. Since $R=1/k$ and $M\propto R^2$ at fixed $\gamma$ and $g_*$, $\dd\ln R=\dd\ln M/2$, and
the present PBH mass function per logarithmic mass interval is
\begin{equation}
 \psi(M)\equiv\frac{1}{\rho_{\rm DM,0}}\frac{\dd\rho_{\rm PBH,0}}{\dd\ln M}
 \simeq\frac{1}{2}\mathcal G(M)\,\beta(M).
 \label{eq:pbh_psi}
\end{equation}
The total dark matter fraction in PBHs is
\begin{equation}
 f_{\rm PBH}\equiv\frac{\Omega_{\rm PBH}}{\Omega_{\rm DM}}=\int_0^\infty\psi(M)\,\frac{\dd M}{M}.
 \label{eq:pbh_total}
\end{equation}

\begin{figure}[tbp]
\centering
\includegraphics[width=\linewidth]{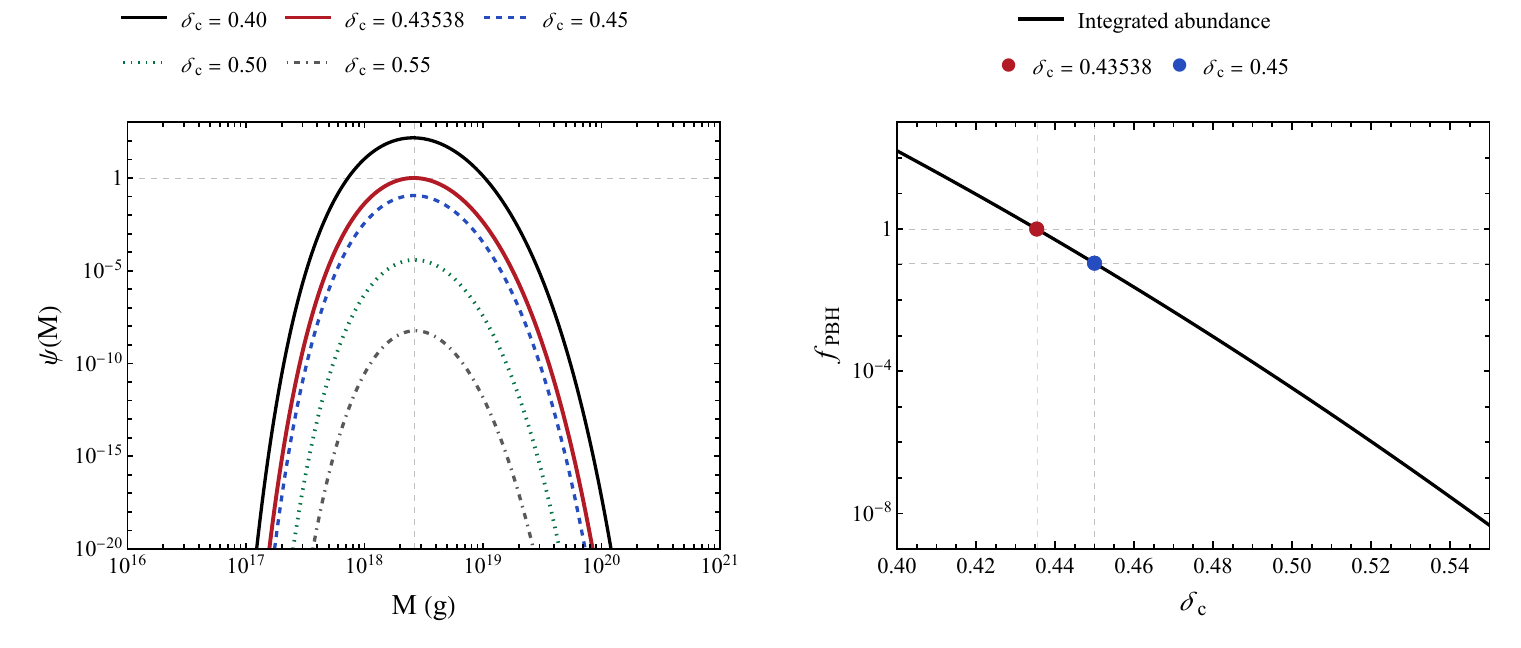}
\caption{\emph{Left:} present PBH abundance per logarithmic mass interval for five collapse
thresholds; the vertical line marks the peak of the red curve. \emph{Right:} integrated abundance
as a function of $\delta_c$ for the same curvature spectrum and $\gamma=0.2$. The blue point marks
the benchmark $\delta_c=0.45$, with $f_{\rm PBH}\simeq0.11$; the red point marks the threshold
$\delta_c\simeq0.435$ for which $f_{\rm PBH}=1$. Values above unity indicate overproduction.}
\label{fig:pbh_present}
\end{figure}

For the benchmark threshold $\delta_c=0.45$ we obtain $f_{\rm PBH}\simeq0.11$. As shown in the
left panel of Fig.~\ref{fig:pbh_present}, the mass function peaks at
$M\simeq2.65\times10^{18}\,\mathrm{g}$ on our grid, slightly below the maximum of $\beta(M)$
because of the factor $\mathcal G(M)\propto M^{-1/2}$. The peak mass hardly changes over the range
of thresholds considered, whereas the integrated abundance changes by orders of magnitude: for
$\delta_c=0.50$ and $0.55$ we find $f_{\rm PBH}\simeq3.38\times10^{-5}$ and $4.63\times10^{-9}$,
while for $\delta_c=0.40$ the estimate exceeds the observed dark matter density by a factor of
about $159$.

Keeping the inflationary parameters fixed, the threshold that reproduces the observed dark matter
density is $\delta_c\simeq0.4354$. For this illustrative case the median of the mass-weighted
distribution is $2.63\times10^{18}\,\mathrm{g}$, and the central $90\%$ of the PBH energy density
lies in
\begin{equation}
 1.39\times10^{18}\,\mathrm{g}<M<5.13\times10^{18}\,\mathrm{g}.
 \label{eq:pbh_mass_interval}
\end{equation}
That a change of $\delta_c$ by only $0.015$ raises the abundance from $11\%$ to unity illustrates the sensitivity of the Gaussian tail in Eq.~\eqref{eq:pbh_beta}.
\subsection{Observational constraints}
\label{sec:pbh_constraints}

We compare the mass functions of Sec.~\ref{sec:pbh_present}
with selected limits from Hawking radiation and gravitational
microlensing.

At the low-mass end, we consider the diffuse
$\gamma$-ray measurements of INTEGRAL/SPI and
COMPTEL~\cite{Berteaud2022SPI,Coogan2021Comptel},
together with constraints from the Galactic
$511\,\mathrm{keV}$ annihilation line and the local
cosmic-ray electron and positron flux measured by
Voyager~1~\cite{DeLaTorreLuque2024PBH,
DeLaTorreLuque2025Erratum}.
We also include constraints from Planck measurements
of CMB anisotropies, which are sensitive to the energy
injected into the primordial plasma by evaporating
PBHs~\cite{Clark2017PlanckPBH}.
At higher masses, we consider the X-ray microlensing
limit from NICER for an Einasto halo and the point-lens
limit from a reanalysis of the Subaru/HSC
observations~\cite{Tamta2024NICER,Croon2020HSC}.

Let $f_{\max,i}(M)$ be the upper limit from observation
$i$ on the dark matter fraction in PBHs of a single
mass $M$. For an extended distribution, the fraction
contributed by a logarithmic mass interval is
$\psi(M)\,\dd\ln M$. If the signal is linear in the
PBH abundance and subject to a single upper limit,
the contributions of different masses add in proportion
to $\psi(M)/f_{\max,i}(M)$~\cite{Carr2017Extended}.
We therefore evaluate, separately for each observation,
\begin{equation}
    I_i(D_i)=
    \int_{D_i}
    \frac{\psi(M)}{f_{\max,i}(M)}
    \frac{\dd M}{M},
    \label{eq:pbh_constraint_integral}
\end{equation}
where $D_i$ denotes the overlap between the mass range
of the observational constraint and the numerical
mass grid used in our calculation. For the updated
$511\,\mathrm{keV}$ and Voyager~1 limits, we restrict
the integration to the range over which
$f_{\max,i}(M)\leq1$.
Under the assumptions stated above, the integral over
the full distribution must satisfy $I_i\leq1$, whereas
the restricted integral measures only the contribution
from $D_i$.

We keep the normalisation of Eq.~\eqref{eq:pbh_total}
and do not extrapolate the observational curves beyond
their tabulated ranges. For limits derived from fits
to several spectral bins,
Eq.~\eqref{eq:pbh_constraint_integral} is only an
approximate diagnostic.

\begin{figure}[tbp]
    \centering
    \includegraphics[width=\linewidth]{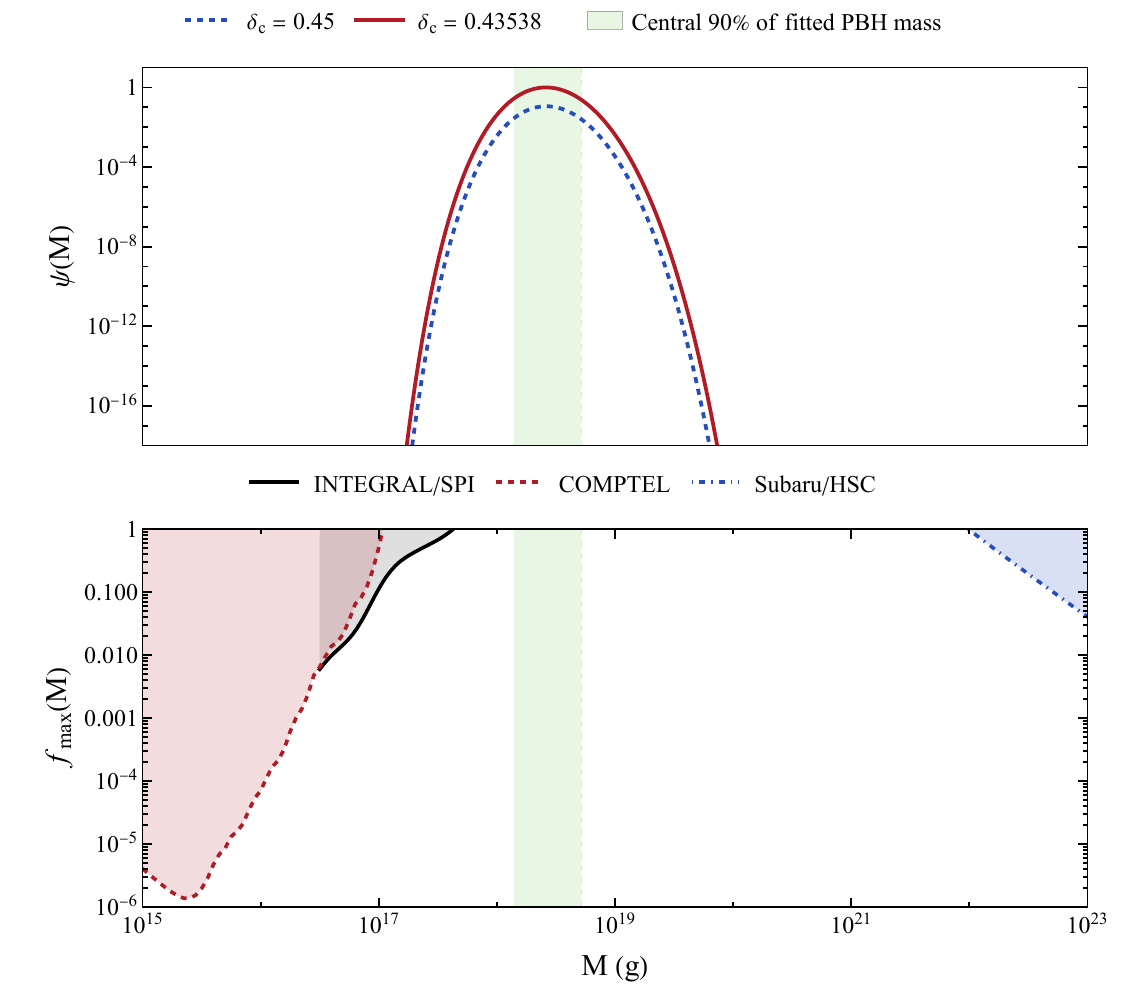}
    \caption{
    \emph{Upper panel:} present-day PBH mass function
    for the benchmark threshold $\delta_c=0.45$
    (dashed blue) and for the fitted threshold
    $\delta_c\simeq0.43538$ (solid dark red), for which
    $f_{\rm PBH}=1$ within our adopted abundance
    prescription. The vertical cyan band in both panels
    contains the central $90\%$ of the PBH mass density
    in the fitted case.
    \emph{Lower panel:} monochromatic upper limits on
    the PBH dark matter fraction from INTEGRAL/SPI,
    COMPTEL, the Galactic $511\,\mathrm{keV}$ line,
    Voyager~1, Planck CMB anisotropies and Subaru/HSC.
    The light-gray regions are excluded by at least one
    of the displayed observations for a monochromatic
    PBH population, under the assumptions of the
    corresponding analysis. The NICER limit lies above
    unity throughout its tabulated mass range and is
    omitted from the figure. The extended mass
    distributions are tested using
    Eq.~\eqref{eq:pbh_constraint_integral}.
    }
    \label{fig:pbh_constraints}
\end{figure}

The mass interval~\eqref{eq:pbh_mass_interval} lies
between the upper end of the COMPTEL table, at
$M\simeq10^{18}\,\mathrm{g}$, and the lower end of
the NICER table, at
$M\simeq2.5\times10^{19}\,\mathrm{g}$
(Fig.~\ref{fig:pbh_constraints}).
Among the seven observational datasets considered,
COMPTEL covers the largest share of the fitted PBH
mass density, amounting to approximately $0.5\%$.

The largest contribution to
Eq.~\eqref{eq:pbh_constraint_integral} comes from
INTEGRAL/SPI, with
$I_{\rm SPI}\simeq1.75\times10^{-9}$ for the benchmark
and $4.52\times10^{-8}$ for the fitted case.

The additional evaporation constraints probe the
low-mass tail of the distribution. In the fitted
case, the Galactic $511\,\mathrm{keV}$ line gives
$I_{511}\simeq5.12\times10^{-17}$, while the
contributions from Voyager~1 and Planck CMB
anisotropies are smaller than $10^{-37}$ and
$10^{-50}$, respectively. The corresponding
contributions are even smaller for the benchmark
threshold. These small values reflect the rapid
suppression of the predicted PBH mass function
towards lower masses.

The bulk of the predicted distribution thus lies
within the asteroid-mass window, where PBHs remain
viable candidates for a substantial fraction of
the dark matter~\cite{CarrKuhnel2020,GreenKavanagh2021}.
The portions of both mass distributions probed by
the observational limits considered here give
negligible contributions to
Eq.~\eqref{eq:pbh_constraint_integral}.
However, none of the seven datasets covers the
central mass interval~\eqref{eq:pbh_mass_interval}.
Consequently, although the selected observational
constraints provide no evidence for excluding
either distribution within the adopted diagnostic,
this comparison alone cannot establish the
observational viability of the fitted scenario
as an explanation of all of the dark matter.

\section{Conclusions and discussion}\label{sec:conclusions}

The point at which radial slow roll becomes unstable and the point at which the trajectory begins to
turn can be widely separated. During the stable phase, Hubble friction suppresses the angular
velocity; once the slope exceeds $s_c$, the angular velocity must recover before it can affect the
radial equation. The departure condition~\eqref{eq:dep} accounts for this delay and explains why, for
the same potential, a smaller initial angular velocity produces a stronger feature in the background.

The delay also determines how angular fluctuations contribute to the final curvature perturbation.
During the nearly radial phase, a small change of the conserved angular momentum shifts the time at
which the trajectory returns to HI, and the $\delta N$ calculation relates this shift to the
fractional perturbation of the angular velocity. Once the time dependence of the radial motion is
retained, the resulting linear estimate agrees with the coupled mode calculation to within $0.07\%$
for the 51 modes tested near the peak. The maximum of the spectrum occurs for modes that exit about
$1.5$ e-folds after the minimum of the angular velocity.

The two changes of slope in the potential~\eqref{eq:pbh-potential} allow the large-scale spectrum and
the small-scale enhancement to arise in different stages of the evolution. With $N_*=-60$, the first
stage of HI gives $A_s\simeq2.10\times10^{-9}$, $n_s\simeq0.9697$ and $r\simeq1.68\times10^{-3}$,
while the intermediate SR stage produces a peak $\mathcal P_{\mathcal R}\simeq0.037$ at
$k\simeq5.49\times10^{13}\,\mathrm{Mpc}^{-1}$ in the linear spectrum. In flat field space, the angular velocity rapidly decays, 
and the trajectory becomes nearly radial. With the same potential shape,
duration of inflation and scalar amplitude at the pivot, the peak power
is only $1.18$ times the pivot value in the flat model, compared with
$1.76\times10^7$ times the pivot value in the hyperbolic model.

For Gaussian curvature perturbations and radiation domination at re-entry, the resulting extended
mass distribution peaks near $2.6\times10^{18}\,\mathrm{g}$. For a collapse threshold $\delta_c=0.45$
the integrated PBH fraction is about $0.11$, and $\delta_c\simeq0.435$ gives $f_{\rm PBH}\simeq1$.
The latter value was obtained by imposing the observed dark matter abundance, so an independent
determination of the threshold for the adopted smoothing would be needed to turn it into a
prediction. Counting conventions matter at the same level: with $\beta={\rm erfc}(\delta_c/\sqrt2\sigma)$
and the measure $\dd\ln M_H$, the abundance at $\delta_c=0.45$ is ten times larger. The central
$90\%$ of the fitted PBH mass density lies between $1.39\times10^{18}$ and
$5.13\times10^{18}\,\mathrm{g}$; the seven observational curves used here probe only the tails of this
distribution and cannot by themselves establish the viability of the all-dark-matter case.

A second question concerns more fields~\cite{BjorkmoMarsh2019}. For a potential independent of all
angular coordinates, $V=V(\phi)$, the homogeneous trajectory in $\mathsf H^d$ remains in a fixed plane,
and the delay calculation applies for any $d\geq2$. The $d-2$ perturbations transverse to this plane,
however, require a separate analysis through both transitions. An angular dependence of the potential
exerts a torque and removes the planar reduction; it would be interesting to determine how strongly
this changes the departure time when the residual angular velocity is very small.

It is instructive to compare this mechanism with other multifield routes to PBH dark
matter. In Refs.~\cite{Ashoorioon:2020hln,Ashoorioon:2022raz} PBHs arise at the
\emph{end} of a double-field inflationary phase: bubbles of the true vacuum, nucleated
during inflation, collapse into black holes, and the mass distribution is controlled by
how inflation ends. Ref.~\cite{Ashoorioon:2020hln} showed that this can account for all
of the dark matter with masses $10^{-17}$--$10^{-13}M_\odot$, the window in which our
distribution also lies, while Ref.~\cite{Ashoorioon:2022raz} applied the same idea to
heavier, LIGO-mass PBHs and to the gravitational-wave background inferred from pulsar
timing. In the present scenario, by contrast, the PBHs originate from an enhancement of
the curvature perturbation \emph{during} inflation, produced by the exchange of stability
between two attractors on a curved field space, and require no first-order transition.
The two mechanisms therefore leave different imprints.

\section*{Data availability}

Table~\ref{tab:newmodel} lists the parameters and
initial conditions of the two-transition model.
The numerical calculations presented in this work
were performed using \textsc{Mathematica}, including
the background evolution, the coupled two-field
Mukhanov--Sasaki equations, the semi-analytical
$\delta N$ calculation and the estimation of the
PBH mass distribution and abundance.

For the observational comparison, we digitised
the black curve in Fig.~3 of
Ref.~\cite{Berteaud2022SPI} and used the tabulated
constraints from COMPTEL, NICER, Subaru/HSC,
the Galactic $511\,\mathrm{keV}$ line, Voyager~1
and Planck CMB anisotropies distributed through
the public
\href{https://github.com/bradkav/PBHbounds}
{\texttt{PBHbounds}} repository.
The updated Galactic evaporation constraints
incorporate the corrections reported in
Ref.~\cite{DeLaTorreLuque2025Erratum}.

\appendix
\section{Local stability of the inflationary branches}\label{app:dynamics}

The distinction between a fixed velocity and a fixed field value matters for the transition. With $v=\phi'$ the homogeneous equations~\eqref{eq:phipp} and \eqref{eq:wp} form a system for $(\phi,v,w)$. The angular coordinate is cyclic for $V=V(\phi)$, and
\begin{equation}
 J=a^3 H f(\phi)w
\end{equation}
is conserved. Thus the sign of $w$ is preserved for $H>0$ and $f>0$. A precisely radial solution stays radial even when it is unstable. A trajectory with a small nonzero $J$ can approach this solution and later depart from it.

For $\phi\gg L$ we set $f_{,\phi}/f\simeq1/L$. Holding $s$ fixed then closes the system in the velocity plane,
\begin{align}
 v'&=-(3-\epsilon)(v+s)+w^2/L,\nonumber\\
 w'&=-(3-\epsilon+v/L)w,\qquad \epsilon=(v^2+w^2)/2 .
\end{align}
Its fixed points describe rolling solutions. For a varying slope they give instantaneous reference velocities. To test their local stability~\cite{Strogatz2015} we vary both velocities, including their contribution to $\epsilon$. The Jacobian is
\begin{equation}
 {\cal J}=
 \begin{pmatrix}
 v(v+s)-(3-\epsilon)&w(v+s+2/L)\\
 w(v-1/L)&w^2-(3-\epsilon+v/L)
 \end{pmatrix}.
\end{equation}
On the SR branch $(v,w)=(-s,0)$ the two eigenvalues are
\begin{equation}
 \lambda_v=-(3-s^2/2),\qquad \lambda_w=s/L-3+s^2/2 .
\end{equation}
The radial eigenvalue is negative throughout inflation. For positive $s$ the angular eigenvalue passes through zero at $s_c$ in Eq.~\eqref{eq:sc}. Exactly at the crossing linearisation alone does not determine stability along the angular direction.

On either HI branch $v_*=-(3-\epsilon_*)L$ and $v_*(v_*+s)=-w_*^2$. Substitution gives
\begin{equation}
 {\rm tr}\,{\cal J}_*=-(3-\epsilon_*),\qquad
 \det{\cal J}_*=2(1+y)\frac{w_*^2}{L^2},\qquad
 3-\epsilon_*=\frac{3}{1+y},\quad y=\frac{Ls}{2}.
\end{equation}
The trace is negative and the determinant is positive wherever $w_*^2>0$. The eigenvalues are
\begin{equation}
 \lambda_\pm=\frac{1}{2}\left[-(3-\epsilon_*)\pm
 \sqrt{(3-\epsilon_*)^2-8(1+y)w_*^2/L^2}\right].
\end{equation}
Both signs of $w_*$ therefore give attracting solutions. They merge with SR at $s_c$, where the determinant vanishes. The symmetry under $w\to-w$ and the emergence of two stable branches on the unstable side of SR give the supercritical pitchfork described in Sec.~\ref{sec:exchange}.

For a drifting slope, the angular equation instead gives
\begin{equation}
 \ln\left|\frac{w(N)}{w_i}\right|=
 -\int_{N_i}^{N}\left(3-\epsilon+
 \frac{f_{,\phi}}{f}\,\phi'\right)\dd N' .
\end{equation}
This relation holds without the large-radius approximation. A change of sign of the integrand reverses the evolution of $|w|$. Its accumulated integral determines how much of the earlier suppression has been recovered. This is the origin of the delay studied in Sec.~\ref{sec:transition}.

\bibliographystyle{jsty3-author}
\bibliography{bibliography}
\end{document}